\RequirePackage{booktabs}

\documentclass[sn-apa]{sn-jnl}

\usepackage{graphicx}%
\usepackage{multirow}%
\usepackage{amsmath,amssymb,amsfonts}%
\usepackage{amsthm}%
\usepackage{mathrsfs}%
\usepackage[title]{appendix}%
\usepackage{xcolor}%
\usepackage{textcomp}%
\usepackage{manyfoot}%
\usepackage{booktabs}%
\usepackage{algorithmicx}%
\usepackage{algpseudocode}%
\usepackage{listings}%
\usepackage{mathtools,notoccite}
\usepackage{amssymb}
\usepackage{enumerate}
\usepackage[shortlabels]{enumitem}
\usepackage{array,float,multirow,graphicx,setspace,cleveref,url,titlesec}
\usepackage{chngcntr,rotating,pdflscape}
\usepackage[ruled,vlined,linesnumbered]{algorithm2e}
\usepackage{lineno,color,lscape,url}
\usepackage[autostyle]{csquotes}
\usepackage{hyperref}
\usepackage{calligra}
\usepackage{lmodern}
\usepackage{tocloft}
\usepackage{subcaption}
\usepackage{caption}
\usepackage[singlelinecheck=false]{caption}
\usepackage[labelfont=bf]{caption}
\DeclareCaptionType{equ}[Equ.][]
\usepackage{wrapfig}
\usepackage{adjustbox}
\usepackage{ragged2e}
\usepackage{cuted}
\usepackage{etoolbox}
\usepackage{easy-todo}
\usepackage{fixltx2e}
\usepackage{gb4e}
  \noautomath
\usepackage{emptypage}
\usepackage[english]{babel}
\newcommand*{\Scale}[2][4]{\scalebox{#1}{$#2$}}%
\usepackage{xparse}
\theoremstyle{thmstyleone}%
\theoremstyle{thmstyletwo}%

\theoremstyle{thmstylethree}%

\newcommand\blfootnote[1]{%
  \begingroup
  \renewcommand\thefootnote{}\footnote{#1}%
  \addtocounter{footnote}{-1}%
  \endgroup
}
\begin{document}

\title[Article Title]{Conceptualising a framework to analyse impacts influenced by interrelated social actors}


\author*[a]{\fnm{P.} \sur{Banerjee}}
\author[a]{\fnm{S.} \sur{Choudhury}}







\abstract{Outcomes of policy designs are often vulnerable to unexpected deviations due to the behavioural heterogeneities among different categories of social actors, such as individuals, groups of individuals or institutions and varying degrees of cooperation and conflicts between them. Such actors may even have common goals despite having conflicts of interest, contrasting beliefs and/or capabilities and get impacted due to influences of interrelated social actors. We have conceptualised a framework for simulating social system scenarios that can aid in understanding the non-linear dynamics of social system scenarios and guide in attuning policy designs to achieve desired outcomes through analysis of the impacts due to the influence networks formed by the interrelated actors. To test our proposal, we utilised the framework to simulate and analyse ten years of the primary education system scenario of rural West Bengal in India and correlated the impacts of its influence networks on its outcomes.}

\keywords{Social Systems, Artificial Societies, Policymaking, Capability Theory}



\maketitle
\blfootnote{\noindent \textsuperscript{a} Department of Computer Science, National Institute of Technology Durgapur, India. \\
Email: \texttt{pradiptapb@gmail.com}}

\section{Introduction}\label{sec1}

Policy designs for societal systems pose daunting challenges before social scientists and policymakers since undesirable policy outcomes can result in extensive wastage of human and material resources. Traditional approaches to designing policies tend to take much for granted. They rely on assumptions of homogeneity in social systems, as well as the out-of-touch policy ideas of experts living in echo chambers of their own ideological silos. This leaves a large room for non-linear deviations of the results from the predicted outcomes when the policy gets implemented in reality. This happens because the principle of the superposition theorem does not hold in societal systems where, with every intervention, the system’s characteristics change by assimilating the impacts of the temporal intervention, giving rise to a new system \citep{dt6}. 

\par Furthermore, a social actor in a society (hereafter referred to as an actor) may not simply choose between performing or not performing a task; instead, the qualitative aspect of the actor's performance determines the outcome. An actor's conscious behaviour and attitude towards life, incidents, and decisions are inherently linked to their individual aspirations and ideas, shaped by biologically and cognitively rooted, non-generic interpretations of their environment, information, experiences, and feelings imprinted in their subconscious mind, making this a unique interpretive process that yields varying degrees of overlap and divergence between people. One can even draw an instructive parallel from the commercial domain by examining one of the key drivers of the market failure of the Tata Nano in India, where a stark interpretive divergence emerged between designers and consumers, while shared aspirational norms drove widespread behavioural convergence among prospective adopters. Designers engineered an ultra-affordable car to provide safe four-wheeled mobility for low-income families. However, positioning the vehicle as the "world's cheapest car" attached a social stigma of poverty, demonstrating that even low-income individuals refuse to buy a vehicle explicitly branded as "cheap", preferring to forgo ownership altogether or buy second-hand alternatives, even when they cannot afford a higher-priced car \citep{parsad2021tata, nielsen2023people}. Just as low-income consumers rejected a product branded as a "poor man's car" in favour of aspirational dignity, public policy interventions risk widespread rejection and resource wastage when they overlook contextual factors such as individual physical and cognitive capabilities, cultures, beliefs, aspirations, social status, stigma, and diverse actors' varying subjective interpretations.

\par The non-linear effects of the dynamically varying degrees of cooperation and conflict between elements of evolutionary social systems have been grossly undermined in traditional approaches to policy designs. Addressing these limitations requires a generic framework that can simulate social system scenarios and analyse the impacts due to the networks of influences (hereafter referred to as influence networks) formed by the interactions between contextually interrelated actors in the corresponding scenarios. The analysis of the impacts due to the influence networks can aid in attuning policy designs to achieve desired outcomes.

\par The pioneering research in \cite{sen1990development} regarding "capability theory" highlights the heterogeneity (disparity) in the basic abilities of individuals to convert the same bundle of resources into key functions. However, there has been a lack of consideration of individualistic cognitive skills and their evolution due to manifestations of changing relationships with their contextual environment. A social system consists of individuals with intrinsic heterogeneities who act both individually and collectively while interacting with others in the ambient environment. These actions can lead to the evolution of the total population's behaviour over time \citep{gilbert2005simulation}. Such non-linearity of societal systems has been acknowledged in the modern capability theory \citep{nussbaum2011creating} based on dignity, a list of fundamental capabilities, and a threshold. However, in practice, the approach has not been realised to account for the dynamic nature of an individual's total capability, which evolves based on the intrinsic physical, psychological, and cognitive abilities and contextual interactions of related actors. 

\par Every actor in a society is directly or indirectly interdependent on related actors. The capabilities of such actors are impacted by the influence networks, comprising the varying influences of interrelated actors. The degree to which an actor will be impacted depends on their individually unique attributes and extrinsic factors. These ubiquitous interconnections between actors also explain how, at times, single events, persons and scenarios have pervasive social impacts. Understanding the impacts of the influence networks in social system scenarios can explain why several policies deliver contrasting outcomes in different regions.

\par Modelling and simulation of artificial societies can bridge the gap between the descriptive approach (qualitative) used in the social sciences and the quantitative methods used in the natural sciences by moving the focus on the processes, mechanisms, behaviours that build social reality. Multi-agent-based simulation designs \citep{davidsson2002mas} for artificial societies can facilitate the observation and analysis of the dynamics of the emergent complex behaviour of social system scenarios (hereafter referred to as scenarios). The aim of this paper is to (1) conceptualise a framework that enables the representation of analogous social system scenarios while considering intrinsic heterogeneities and analysing the impacts of their underlying influence networks, and (2) to demonstrate the application of the framework in analysing the impact of influence networks in such scenarios so that it can aid in attuning relevant policy designs for achieving desired outcomes. 

\par For our first aim, following the multi-agent-based simulation design paradigm, we conceptualised a framework based on the theory of human capability \citep{nussbaum2011creating} to enable analogous simulations of different scenarios while considering the varying dynamics of human capability due to relationships with contextually interrelated actors.  

\par To accomplish the second aim, we considered a test case by simulating a period of 10 years of the education system scenario of rural West Bengal in India using the conceptualised framework. We analysed the impacts of the influence networks and highlighted their correlation with the available survey data. For the simulation of the model, we have taken the available data from the ASER Annual Reports \citep{ASER} based upon their pan-India surveys.

\par The following sections present the conceptualisation of a multi-agent-based framework to simulate different analogous societal scenarios, demonstrating its application through a test case of the rural education system in West Bengal, India.

\section{Framework description}\label{sec2}

The core philosophy of capability theory forms the basis for our framework design for policy designs. We acknowledge that the total capability of each agent is the collective outcome of its innate attributes and the external influences of its contextually related actors. The context of this philosophy can be easily perceived through a real-life analogy. For example, for a school-going child, influences of school activities and school friends exert crucial impacts on their capability. When the same child becomes a grown-up adult, even though the person may fondly recall childhood times, school activities, and school friends (all of whom may or may not be in close contact then), they shall not have that deep an impact that they used to be in the person's childhood. Conversely, a child imbibes basic perceptions about money matters from their parents and relevant contextual environments. However, the extent to which the child is receptive to the ideas of parents and other external entities and would then subscribe to their views depends on the intensity of the parent's influence, the child's contextual surroundings and the child's intrinsic behavioural traits, which are albeit randomly inherited components from parents. The child may not be bothered by banking interest rate policies in childhood but can be deeply impacted by them after becoming a grown-up, mature adult. Individuals might bear certain intrinsic belief/value systems with respect to different contexts, which can determine the minimum/maximum extent to which they can be impacted by the influences of various factors. However, the levels of impact exerted by the influences of those factors depend on the interaction scenarios, which vary with time and surrounding contexts. Intuitively, we can compare the total capability of an agent with the total weight of the multi-chamber tank whose chambers are filled with different types of fluid, where each of the chambers is assigned a different fluid and is connected with an inlet pipe through which a chamber's assigned fluid flows into the chamber and connected with an outlet through which the corresponding chamber's fluid is drained. Each chamber in a tank can have varied volumes, and the specific weights of the fluids can also be different. Hence, an agent’s total capability at an instant of time can be visualised as the total weight of the multi-chamber tank that would depend on the individual weights (fixed) of the empty chambers and the weights of the filled-in volumes (variable) of fluids in the corresponding chambers at that time.

\subsection{Total Capability of an Agent}
Our framework design aims to analyse the impacts of the influence networks on the total capability of individual actors. The actors (individual or institutional entities) are represented as agents in the framework. The agents have been considered to be grouped under different contextual agent types to represent specific categories of actors in society, where $a_{i}$ denotes the $i^{th}$ agent type and the total number of agents of a particular agent type $i$ at time $t$ is given by $\left|a_{i(t)}\right|$. To construct artificial societies that are analogous to different real-world scenarios, we conceived a multi-agent framework where each agent has been assigned tuples of two attributes corresponding to a related agent type - i) a fixed intrinsic capability attribute $(R)$ (hereafter referred to as intrinsic attribute) and ii) a variable weight/relationship strength $(W)$ (hereafter referred to as relationship strength). We formulated the total impact ($I$) exerted on an agent's capability by the influence of a related agent in Equation \ref{eq:1}. A point to be noted is that every agent also has a self-capability that can be represented by, for example, $I_{{a^{k}_{i}a^{k}_{i}}_{(t)}}$ for a $k^{th}$ agent of $i^{th}$ type at time $t$ which is the product of the self-intrinsic attribute $R_{a^{k}_{ii}}$ and self-relationship strength $W_{{a^{k}_{i}a^{k}_{i}}_{(t)}}$ of that agent. This self-capability can be thought of as an innate cognitive ability of an agent in the case of individuals and infrastructure/logistics in the case of institutional entities. The self-intrinsic attribute can similarly be thought of as the maximum ability to exert in the case of individuals and maximum resources for development in the case of institutional entities. Similarly, the self-relationship strength can be thought of as the mindset to exert in the case of individuals and resources utilised for development in the case of institutional entities.  It is evident from this setting that the maximum impact value that can be exerted on an individual agent by any related agent type is $1$. Utilising the total impact ($I$) on an agent by one of its related agents, we calculated its total capability ($T$) as shown in Equation \ref{eq:2}, which represents the cumulative outcome of all intrinsic and external impacts. It can also be noted that in due course of time, the history of impacts exerted by related agents also gets embedded in the total capability value of an agent through the evolution of its total capability.

\begin{equ} 
\begin{equation} \label{eq:1}
	I_{{a^{k}_{i}a^{m}_{j}}_{(t)}} =  R_{a^{k}_{ij}} \times W_{{a^{k}_{i}a^{m}_{j}}_{(t)}}
\end{equation} 
 \caption{\small\textbf{Impact exerted on the total capability of an agent of $i\textsuperscript{th}$ agent type by one of its related agents belonging to an agent of $j\textsuperscript{th}$ agent type at time $t$}}  
 \small An agent denoted as $a^{k}_{ij(t)}$ implies the $k^{th}$ agent of $i^{th}$ type in context of relationship with $j^{th}$ agent type. We have considered $I_{{a^{k}_{i}a^{m}_{j}}_{(t)}}$ to represent the impact exerted on the capability of $k^{th}$ agent of $i^{th}$ agent type by a related $m^{th}$ agent of $j^{th}$ agent type at time $t$. $R_{a^{k}_{ij}}$ represents the intrinsic attribute of the $k^{th}$ agent of $i^{th}$ type with respect to $j^{th}$ agent type. The value of the intrinsic attribute $R_{a^{k}_{ij}}$ denotes the maximum impact that can be exerted by agents of $j^{th}$ agent type on the $k^{th}$ agent of $i^{th}$ agent type at any instance of time. The value of  $R_{a^{k}_{ij}}$ is fixed for $a^{k}_{i}$ for all its related agents of $j^{th}$ agent type and its range of values can be between $0$ to $1$. $W_{{a^{k}_{i}a^{m}_{j}}_{(t)}}$ denotes the relationship strength of $a^{k}_{i}$ of $i^{th}$ agent type with $a^{m}_{j}$ of $j^{th}$ agent type at time $t$. The relationship strengths evolve based on changes in scenarios and outcomes of mutual interactions. The fixed value for intrinsic attribute $R_{a^{k}_{ij}}$ has been assigned a range of $(0,1)$, and $W_{{a^{k}_{i}a^{m}_{j}}_{(t)}}$ can have values within a range of$(-1,1)$, which makes room for representing dynamic variation between conflicting to supportive relationships. Setting the ranges this way provides the scope to aptly account for the intrinsic heterogeneity and varying degrees of conflicts/cooperation amongst the agents. Such an arrangement also provisions that even though the value of the intrinsic attribute of an agent with regard to a specific agent type is fixed, the relationship strengths between related agents of that agent type can be different and vary based on specific conditions resulting in changes in the total capability of the agent.
\medskip
\hrule
\end{equ}

\begin{equ}[]
  \begin{equation}\label{eq:2}
	\resizebox{.92\linewidth}{\height}{$T_{a^{k}_{i(t)}} =  max\left(min\left( \frac{\mathop{\Scale[1]{\sum}}\limits_{\forall j : a_{j} \neg \perp\!\!\!\perp a_{i}} \left( \mathop{\Scale[1 ]{\sum}}\limits_{\forall m : a^{m}_{j} \neg \perp\!\!\!\perp a^{k}_{i}} I_{{a^{k}_{i}a^{m}_{j}}_{(t)}}\right)}{n}, 1\right),0\right)$}
  \end{equation}
   \caption{\small\textbf{The total capability of an agent at time $t$}} 
   \small $T_{a^{k}_{i(t)}}$ represents the total capability of the agent $a^{k}_{i}$ at time $t$. The total capability incorporates impacts due to all its related agents of contextually related agent types. Evidently, we have normalised the aggregate of cumulative impacts on an agent within the range of $0$ to $1$ so that the total capability of an agent is neither negative nor more than the maximum permissible value of $1$.
\medskip
\hrule
\end{equ}

\par  Every agent in a social system scenario can be considered to be connected with each other since each agent is impacted to a certain level due to the direct or indirect influences of the other agents. The influence networks comprising related agents through which they are impacted by each other in contextual scenarios comprise cliques \citep[Ch.\ 34, p.\ 1086]{cormen2022introduction} of several sizes with agents (that can be perceived as nodes) of heterogeneous categories (agent types). Estimating initial relationship strengths of the links (connection edges) between the agents, having different values of their fixed intrinsic attributes, so that the total capabilities of the nodes can be matched with the real-life scenario based on the analysis of the empirical data from surveys, etc., is analogous to a load balancing problem. Load balancing problems are algorithmically NP-Complete. The total capabilities of the agents of different agent types are also non-linearly interdependent on the total capabilities of the related agents of other types. In the scenarios representing social systems, the agents exhibit non-linear evolutionary behaviours due to their interdependence on each other. Due to these facts, Machine Learning (ML) tools are also not suitable for estimating the initial relationship strengths between the agents. This is because ML models are based on mathematical optimisation techniques at their core \cite{machine2019} and cannot operate on interdependent variables. Thereby, for the data initialisation of the agents, we used an intuitive approximation solution to estimate the values of intrinsic attributes and corresponding relationship strengths of the agents such that their total capabilities form an analogy with the available empirical data analysis. At startup, both the intrinsic attributes ($R$) and corresponding relationship strengths ($W$) shall be assigned to the same sub-ranges of random values between $0$ to $1$ based on the categorical divisions as per the available data analysis so as to set up the simulated artificial society scenario analogous to the real scenario. This mechanism has been illustrated in detail in the discussion of the simulation of the test case in the next subsection. For the offspring of agents spawned at startup, their relationship strengths ($W$) will be assigned the same sub-ranges of random values corresponding to their inherited intrinsic attributes ($R$). 

\subsection{Inheriting Attributes from Parents}
The attributes of human beings differ not only with respect to their physical traits but also their behavioural and cognitive abilities, which are heterogeneous. Everyone is unique, having several dependencies upon both external factors and internal genetic characteristics \citep{isles2000imprinted,thompson2001genetic,shaw2006longitudinal,narr2007relationships} through inheritance, relating to biological evolution. The ability to cope with stress or proneness to get stressed also has several genetic dependencies \citep{albert2014serotonin}, even though the specific genes contributing to these phenomena are yet to be specified. These variances in abilities correlate to mental and cognitive disorders, posing more sets of capability variances. Studies in \cite{berg2016genetic, rimfeld2016true} show the effect on intrinsic mental and cognitive capabilities can persist throughout the lifetime of individuals. It has been highlighted in \cite{armstrong2019earliest, schmidt2018chips} that the prenatal physical and mental conditions of both mothers and fathers implicate the primary impacts on the offspring's intrinsic traits. The extensive studies presented in \cite{ashraf2018macrogenoeconomics, arbath2018diversity} highlight the considerable socio-economic effects due to variances in the innate capabilities and demographic mixes and show that genetic mixes that are not too diverse or uniform can considerably exert more socially productive impacts. We have also considered this aspect of genetic evolution in our framework by modelling the offspring generation mechanism based on Algorithm \ref{Algo1}. In our algorithm for the inheritance of a child's attributes from its parents, we have incorporated this aspect of genetic diversity.

\par We have considered the magnitude difference between a parent couple (father and mother) with respect to a specific attribute as $\Delta_{Attribute}$. The value range for the parents’ attributes is set from $0$ to $1$. Apart from outlier cases, the values of attributes of the mother and father in a parent couple, which constitute their individual total capabilities, generally shall not differ by a large margin. Intuitively, we have considered the difference margin for $\Delta_{Attribute}$ as too similar if it is less than $0.05$ and excessively diverse if it is more than $0.15$. Value differences between $0.05$ and $0.15$ would symbolise the optimum mix in our model, which would have a greater probability of breeding the offspring with high values for the intrinsic attributes. Algorithm \ref{Algo1} shows how the offspring agents shall inherit the intrinsic attributes ($R$) from their parents.

\begin{algorithm}[]
	\SetAlgoLined
	\setcounter{AlgoLine}{0}
	initialize: $\Delta_{Attribute} = \mid Attribute_{(Father)} - Attribute_{(Mother)} \mid$; \tcp*[h]{\footnotesize{Absolute difference between attribute values of Father and Mother at time $t$}}\\
	\uIf{$\Delta_{Attribute} \leq 0.05$}
	{
		\uIf{$Attribute_{(Father)} \geq Attribute_{(Mother)}$}
		{
			$Attribute_{(Child)}$ = $random(Attribute_{(Mother)}$, $Attribute_{(Father)})$\;
		}
		\uElse
		{
			$Attribute_{(Child)}$ = $random(Attribute_{(Father)}$, $Attribute_{(Mother)})$\;
		}
	}
	\uElseIf{$\Delta_{Attribute} \leq 0.15$}
	{
		$z = max(Attribute_{(Father)}, Attribute_{(Mother)})$\;
		$Attribute_{(Child)}$ = $random(z - \Delta_{Attribute}, min(1, z + \Delta_{Attribute}))$\;
	}
	\uElse{
		$z = min(Attribute_{(Father)}, Attribute_{(Mother)})$\;
		$Attribute_{(Child)}$ = $random( max(z - \Delta_{Attribute},0), z + \Delta_{Attribute})$\;
	}
	\caption{Inheritance of Attributes from Parents to Child \\ at time $t$}   
	\label{Algo1}
\end{algorithm}

\subsection{Thresholds for evaluating agent performances}
Estimating levels of improvement in performance regarding human development is subjective to the context of different regions and their corresponding qualitative and quantitative aspects. Changes in these aspects are generally not sudden but rather gradually evolve over long time periods with simultaneous changes in outcome expectations. Intuitively, we have considered the concept of threshold values in our framework, which will be used to estimate the performance of the agents after each simulation cycle and serve as the basis of the evolution of the influence networks depending on the transformation of the total capabilities of the agents. A cycle in the simulation scenario is the contextual time-step size considered for the scenarios. Since the outcome expectations do not generally change over long time periods, we can consider the threshold values as fixed for limited time periods. The mechanism shown in Equation \ref{eq:threshold} for setting the threshold value of an agent type has an intuitive progressive measure of assessing the development of the total capability of the agents of the corresponding type. The equation is set up such that the threshold value for an agent type would also become $1$ when all agents of that type would attain the desired highest capability of $1$. The threshold values are initiated at the startup of the simulation. If required, their values can be updated at the end of a particular observation period to set the threshold value for the next observation period.

\begin{equ}[]
\begin{equation} \label{eq:threshold}
	L_{i} =  {GM}(T_{a^{k}_{i}}) + \frac{1-  {GM}\times(T_{a^{k}_{i}})}{2} \text{ at $t=0$  }
\end{equation}
   \caption{\small\textbf{The threshold value ($L$) for evaluating the performance of the agents of $i\textsuperscript{th}$ agent type}}  
   \small The threshold for an agent type is calculated at startup as the midrange point value between the highest possible value $1$ and the geometric mean $GM$ of the initialised values of total capabilities of all existing agents of that type in the scenario. Although, ideally, every agent should possess the maximum total capability value of $1$; in reality, this is not the case due to both intrinsic and extrinsic factors associated with it. Based on the modern theory of capability for human development \citep{nussbaum2011creating}, a developed region would have more agents with higher total capability values than a not-so-developed one. Each agent type has been assigned a specific desired threshold ($L$) for total capability value representing the desirable minimum total capability value $T$ for agents of the corresponding agent type. For example, $L_{i}$ denotes the desired minimum total capability value for $i^{th}$ type agents. The agent type-specific threshold value for an agent type shall serve as the evaluation benchmark for the evolution of the total capabilities of agents of that type in the corresponding scenario. It would also provide a realistic analogy of success and failure. For example, an agent is considered to be successful in achieving the desired outcomes if its total capability ($T$) is more than the desired threshold value $L$ (even if it is less than $1$). In contrast, an agent is considered to have been not able to succeed if it does not attain the minimum desired threshold value assigned for its agent type. 
\medskip
\hrule
\end{equ}

\par The performance of every agent from all agent types is calculated after the completion of each cycle based on its corresponding assigned desirable total capability $L$ value. The performance change factor denoted by $F_{a_{{i(t)}}^k}$ is calculated based on the performance of $k^{th}$ agent of $i^{th}$ agent type at time $t$, as shown in Table \ref{tab:2changefactor}. The minimum and maximum range of values that have been considered for all attributes of the agents is illustrated in Table \ref{tab:1range}.

\begin{table}[]
\begin{subtable}{\textwidth} 
\centering
	\begin{tabular}{|c|c|}
		\hline
		\textbf{Attributes}                       & \textbf{Range}  \\ \hline
		Total Capability ($T$)            & (-1,1) \\ \hline
		Threshold for minimum desired capability ($L$)   & (0,1)  \\  \hline
		Relationship strength ($W$)              & (-1,1) \\ \hline
		Intrinsic attribute ($R$)        & (0,1)  \\ \hline
		Performance change factor ($F$)       & (-2,2) \\ \hline
	\end{tabular}
\caption{The minimum and maximum range of the attributes}
	\label{tab:1range}   
 \medskip
\end{subtable}
\\%
    \begin{subtable}{\textwidth}
    \centering
	\begin{adjustbox}{width=\textwidth}
	\begin{tabular}{|c|c|c|c|}
		\hline
		\textbf{State at time ${t-1}$}       & \textbf{State at time ${t}$} & \textbf{Magnitude Change}  & \textbf{Change Factor ($F_{a_{{i(t)}}^k}$)} \\ \hline
		Desirable   & Desirable    & 0                   & 0             \\ \hline
		Desirable   & Desirable    & +ve                   & 1             \\ \hline
		Desirable   & Desirable    & -ve                   & -1            \\ \hline
		Desirable   & Undesirable  & -ve                   & -2            \\ \hline
		Undesirable & Undesirable  & 0                   & 0             \\ \hline
		Undesirable & Desirable    & +ve                   & 2             \\ \hline
		Undesirable & Undesirable  & +ve                   & 1             \\ \hline
		Undesirable & Undesirable  & -ve                   & -1            \\ \hline
	\end{tabular}
\end{adjustbox}
\end{subtable}
\caption{Evaluation of the performance change-factor $F_{a_{{i(t)}}^k}$ based on the change of total capability} 
\small  \justify{ $F_{a_{{i(t)}}^k}$ can have any one of the values based upon both i) comparison of total capability values between $(t)$ and $(t-1)$,  and ii) the magnitude of qualitative change in the total capability between $(t)$ and $(t-1)$. A scenario would reach a stable equilibrium with desired outcomes when the present state of all its agents become desirable, i.e. more than the corresponding threshold value, and their change factor is equal to $0$. However, if most agents present in the scenario have a change factor of $0$ along with an undesirable state, it would indicate that Malthusian stagnation is prevalent in the scenario. The final objective of policymakers would be to implement policies that increase the total capability of all agents to the highest value of $1$ and achieve stability in that state.}
\label{tab:2changefactor}
\medskip
\hrule 
\end{table}

\subsection{Evolution of agent's relationship strengths}
The increase or decrease in the relationship strengths is modelled to mimic real-life scenarios. We can perceive the phenomenon as analogous to trust-building mechanisms in real-life scenarios. For example, in the trust model proposed in \cite{sutcliffe2012computational}, we observe that the level by which trust wanes or grows at time $t+1$ is dependent both on the existing trust magnitude at time $t$ and the outcome of mutual interaction during the time interval between time $t-1$ and $t$. It is also observed that since trust decays in the absence of positive reinforcements, the trust value wanes by a certain minimum default value with time. However, the waning rate is still subject to the existing trust magnitude. Intuitively, we can draw similar analogies in the societal scenario too for individual and institutional levels, where the temporal changes in the relationship strength of an agent depend on: a) the magnitude of the existing relationship strength with the related agent, b) the existing statuses of their corresponding total capabilities, and c) the measure of the natural tendency of the agents of the agent type to change their total capability in the scenario that is reflected by the $CV$ (coefficient of variation) value of that agent type. Here, the change in relationship strength ($W$) of an agent with a related agent at time $t$ is dependent on its performance change-factor $F$, change in the proportion of impact $P$ due to the influence of the related agent on its total capability, existing relationship strength at time $t-1$ and variability of the total capability values of the agent type. The variability of the total capability values for an agent type can reflect the prevalent dynamics for that agent type in a specific scenario. The variability of total capability values of agents of an agent type is measured by calculating the "coefficient of variation" ($CV$) of the total capabilities of the agents of the corresponding agent type as shown in Equation \ref{eq:mad}. The inclusion of the local variability contexts through the $CV$ values would be helpful in efficiently simulating real-life scenarios. Even though, in general, the intrinsic attributes of agents cannot be changed, the policy designs can be continuously adapted so that they can offset the adverse effects of the contextual variability of capabilities and deliver desired outcomes.

\begin{equ}[]
\begin{equation} 
	CV_{i} =  \frac{MAD(T_{a^{k}_{i(t)}})_{\forall k}}{Median(T_{a^{k}_{i(t)}})_{\forall k}} \text{ at $t=0$  }
\label{eq:mad}
\end{equation}
   \caption{\small\textbf{Calculation of $CV$ values}}  
   \small We have considered the parameter $CV_{i}$ to denote the $CV$ of the $i_{th}$ agent type in the scenario. $CV_{i}$ value represents the relative measure of variability of the total capabilities of the $i_{th}$ agent type, indicating the size of median absolute deviation ($MAD$) in relation to its median. The work in \cite{mad} showed that the measure of $CV$ based on median absolute deviation ($MAD$) is efficient and robust in comparison to that based on the sample mean and standard deviation, which are prone to be adversely affected by outliers and skewed distributions. The value for $CV_{i}$ reflects the extent of variability of total capability values among the population of $i_{th}$ type agents at the time of initiation of the simulation. $CV$ for different agent types can account for the propensity to change their corresponding relationship strengths with time. $CV_{i}$ highlights the existing variability in total capabilities of the agents belonging to the $i^{th}$ agent type that has evolved due to various factors ranging from intrinsic genetic diversities to societal conditions, cultural and demographic aspects, and geopolitical impacts. Although this variability can change with time and context, the changes are not rapid in societal scenarios and instead have gradual evolutionary dynamics over long time periods. The $CV_{i}$ value for each agent type can be considered approximately to be constant for limited time periods. The $CV$ value also acts as a attuning parameter wherein the values of $CV_{i}$ for each agent type initiated at the startup of the simulation can be further fine-tuned to align the artificial society's initialisation with the analysis of available empirical data.
\medskip
\hrule
\end{equ}

\par We have considered $P_{a^{k}_{ij(t)}}$ as the proportion of impact on an agent $a^{k}_{i}$'s total capability due to the influence of agent(s) of $j^{th}$ type at time $t$. The proportion of impact on $a^{k}_{i}$'s total capability by its related agent(s) of $j^{th}$ type is calculated based on their total capabilities at that instance of time. The proportion of impact on $a^{k}_{i}$'s total capability at time $t$ is calculated based on the product of impact due to the influence exerted by a unit of total capability of the related agent(s) of $j^{th}$ type at time $(t-1)$ and total capability of the $j^{th}$ type agent(s) at time $t$. For single link relations, where let $a^{k}_{i}$ is having connection with only one agent $a^{m}_{j}$ of agent type $j$, the proportional impact on total capability of $a^{k}_{i}$ exerted by $a^{m}_{j}$ at time $(t-1)$ and $t$ respectively are calculated as per Equation \ref{eq:4}, \ref{eq:5}. For collection of links, where $a^{k}_{i}$ is related to multiple agents of $j^{th}$ type in a one-to-many connection structure, the proportional impact contribution, $P_{a^{k}_{ij}}$, for all  agents of agent type $j$ connected to $a^{k}_{i}$ at time $(t-1)$ and $t$ respectively are calculated as per Equation - \ref{eq:6}, \ref{eq:7}.

\begin{equ}[]
\begin{align} \label{eq:4}
	P_{a^{k}_{ij(t-1)}} & =  \frac{I_{{a^{k}_{i}a^{m}_{j}}_{(t-1)}}}{T_{a^{k}_{i(t-1)}}}   \end{align}\\
	\begin{align} \label{eq:5}
	P_{a^{k}_{ij(t)}} & = \frac{\frac{I_{{a^{k}_{i}a^{m}_{j}}_{(t-1)}}}{ T_{a^{m}_{j(t-1)}}} \times T_{a^{m}_{j(t)}} } {T_{a^{k}_{i(t)}}} \end{align}\\
\end{equ}

\begin{equ}[]
		\begin{align} \label{eq:6}
		P_{a^{k}_{ij(t-1)}} & =  \frac {\mathop{\Scale[1.5]{\sum}}\limits_{(\forall m : a^{m}_{j} \neg \perp\!\!\!\perp a^{k}_{i})_{(t-1)}} I_{{a^{k}_{i}a^{m}_{j}}_{(t-1)}}} {T_{a^{k}_{i(t-1)}}} \end{align} \\
\begin{adjustbox}{max width=\textwidth}
\parbox{\linewidth}{%
\begin{align} \label{eq:7}
	P_{a^{k}_{ij(t)}} & = \frac {\frac{\mathop{\Scale[1.5]{\sum}}\limits_{(\forall m : a^{m}_{j} \neg \perp\!\!\!\perp a^{k}_{i})_{(t-1)}} I_{{a^{k}_{i}a^{m}_{j}}_{(t-1)}}}{\mathop{\Scale[1.5]{\sum}}\limits_{(\forall m: a^{m}_{j} \neg \perp\!\!\!\perp a^{k}_{i})_{(t-1)}} T_{a^{m}_{j(t-1)}}} \times \mathop{\Scale[1.5]{\sum}}\limits_{(\forall m : a^{m}_{j} \neg \perp\!\!\!\perp a^{k}_{i})_{(t-1)}} T_{a^{m}_{j(t)}}} {T_{a^{k}_{i(t)}}}\end{align} 
}
\end{adjustbox}
\end{equ}

\begin{equ*}[]
	\begin{flalign}\label{eq:8}{W_{{a^{k}_{i}a^{m}_{j}}_{(t)}}} &=
		\begin{cases}
			decay\left( {W_{{a^{k}_{i}a^{m}_{j}}_{(t-1)}}} \right) & \mbox{if } {P_{a_{{ij(t)}}^k}} < {P_{a_{{ij(t - 1)}}^k}} \\
			growth\left({W_{{a^{k}_{i}a^{m}_{j}}_{(t-1)}}}\right) & \mbox{if } {P_{a_{{ij(t)}}^k}} > {P_{a_{{ij(t - 1)}}^k}} \\
			{W_{{a^{k}_{i}a^{m}_{j}}_{(t-1)}}} & \text{otherwise} 
		\end{cases} &&
	\end{flalign}
\begin{flalign}\label{eq:9}{W_{{a^{k}_{i}a^{k}_{i}}_{(t)}}} &=
	\begin{cases}
		decay\left( {W_{{a^{k}_{i}a^{k}_{i}}_{(t-1)}}} \right) & \mbox{if } {F_{a_{{i(t)}}^k}} < {0} \\
		growth\left({W_{{a^{k}_{i}a^{k}_{i}}_{(t- 1)}}}\right) & \mbox{if } {F_{a_{{i(t)}}^k}} > {0} \\
		{W_{{a^{k}_{i}a^{k}_{i}}_{(t-1)}}} & \text{otherwise} 
	\end{cases}&& \end{flalign}
\begin{adjustbox}{max width=.83\textwidth}
\parbox{\linewidth}{%
\begin{flalign}\label{eq:fun} decay\left( {W_{{a^{k}_{i}a^{m}_{j}}_{(t-1)}}} \right) &=min\left(max\left(\left\{ {W_{{a^{k}_{i}a^{m}_{j}}_{(t-1)}}} - CV_{i}\times\left(1 - I_{{a^{k}_{i}a^{m}_{j}}_{(t-1)}} - (0.5 \times {F_{a_{{i(t)}}^k}})\right) \right\}, - 1\right),1\right)&&  \end{flalign}
}
\end{adjustbox}
\begin{adjustbox}{max width=.82\textwidth}
\parbox{\linewidth}{%
	\begin{flalign}\label{eq:fun1}	growth\left({W_{{a^{k}_{i}a^{m}_{j}}_{(t-1)}}}\right)&=max\left(min\left( \left\{ {W_{{a^{k}_{i}a^{m}_{j}}_{(t-1)}}} + CV_{i}\times\left(1 + I_{{a^{k}_{i}a^{m}_{j}}_{(t-1)}} + (0.5 \times {{F_{a_{{i(t)}}^k}}})\right) \right\} ,1\right), -1\right)&&
	\end{flalign} 
 }
 \end{adjustbox}
 \caption{\small\textbf{Equations for calculating the transformed relationship strength utilising $decay()$ and $growth()$ functions}}  \small Equations \ref{eq:8} and \ref{eq:9} illustrates how $W_{{a^{k}_{i}a^{m}_{j}}_{(t)}}$ and $W_{{a^{k}_{i}a^{k}_{i}}_{(t-1)}}$ are calculated in the framework utilising $decay()$ and $growth()$ functions shown in Equations \ref{eq:fun} and \ref{eq:fun1} respectively. They illustrate how $CV_{i}$, the local variability of the $i_{th}$ agent type, is utilised to contextualise the temporal change in the relationship strength between $a^{k}_{i}$ and $a^{m}_{j}$ agent due to transformations in their individual capabilities, performance statuses and proportional impact of $a^{m}_{j}$ on  $a^{k}_{i}$ at time $t$ in a scenario.
 \medskip
\hrule
\end{equ*}

\par The relationship strengths ($W$) between related agents change with time depending upon changes in its own and others' capabilities. We have incorporated this philosophy by modelling the framework to calculate the relationship strength of $a^{k}_{i}$ with $a^{m}_{j}$ at time $t$, after the completion of a simulation cycle for the time interval of $(t-1)$ to $t$. This is calculated based on the relationship strength between $a^{k}_{i}$ and $a^{m}_{j}$ value at time $(t-1)$ and by comparing $P_{a^{k}_{ij(t)}}$ with $P_{a^{k}_{ij(t-1)}}$ values. The relationship strength of $a^{k}_{i}$ with $a^{m}_{j}$ at time $t$ denoted by $W_{{a^{k}_{i}a^{m}_{j}}_{(t)}}$ for single or multiple links (where one-to-many links with agents of agent type $j$ exist) is either kept unchanged from its previous $(t-1)^{th}$ value or is calculated based on the comparison between $P_{a^{k}_{ij(t)}}$ and $P_{a^{k}_{ij(t-1)}}$. If the proportional impact on an agent's present total capability exerted by the related agent(s) of a specific type decreases or increases, the relationship strengths between the agents are calculated through the $decay()$ or $growth()$ functions accordingly. Equations \ref{eq:8} and \ref{eq:9} illustrates how relationship strengths with related agents ($W_{{a^{k}_{i}a^{m}_{j}}_{(t)}}$) and self-relationship strengths ($W_{{a^{k}_{i}a^{k}_{i}}_{(t-1)}}$) are calculated in the framework. Change in the self-relationship strength of an agent depends only on its change factor ($F$) in place of the proportional impact ($P$) of any related agent. The $decay()$ and $growth()$ functions are defined in Equations \ref{eq:fun} and \ref{eq:fun1} respectively. The values of $P_{a_{{ij(t)}}^k}$, $P_{a_{{ij(t - 1)}}^k}$ account for the level of impact on the total outcome of agent $a^{k}_{i}$ during the time interval of $(t-1)$ to $t$ due to influence of the capability growth of the related agents of $j^{th}$ agent type. $F_{a_{{i(t)}}^k}$ accounts for the capability growth status of agent $a^{k}_{i}$ at time $t$ based on its existing total capability. $I_{{a^{k}_{i}a^{m}_{j}}_{(t-1)}}$ denotes the impact due to the $m^{th}$ agent of $j^{th}$ agent type on agent $a^{k}_{i}$ at $(t-1)$ during the simulation. 

\par The $CV$ values are utilised in the $decay()$ and $growth()$ functions for calculating the change in relationship strengths after each cycle in the simulation (based on Equations \ref{eq:fun} and \ref{eq:fun1}). Due to an agent’s performance change factor ($F$) and the existing relationship strength ($W$) value with the related agent(s), the relationship strength of the link(s) between the related agent(s) can even increase despite a decrease in the proportional impact due to the related agent(s) in the existing total capability based upon corresponding performance statuses at that time instance. The defined $decay()$ and $growth()$ functions also account for such scenarios. This mechanism enables the evolutionary improvement or deterioration of mutual relationship strengths.

\subsection{Simulation Analysis based on the Framework}

Algorithm \ref{Algo2} briefly illustrates the conceptualisation of the core process of the framework design that runs during each simulation cycle. 

 \begin{algorithm}[]
	\SetAlgoLined
	\setcounter{AlgoLine}{0}
	initialization\;
	\While{Step}{
		Calculate cumulative impact/total capability\;
		Total Capability compared with corresponding Threshold (minimum capability)\;
		\eIf{$T_{a^{k}_{i(t)}}>=L_{i}$}{
			minimum capability achieved\;
		}{
			lacking minimum capability\;
		}
		Calculate performance change factor ($F_{a_{{i(t)}}^k}$)\; 
		
		Calculate all relationship strengths ($W_{{a^{k}_{i}a^{m}_{j}}_{(t)}} \forall m : a^{m}_{j} \neg \perp\!\!\!\perp a^{k}_{i}$ )\;
}	
\caption{Actions executed by all agents during each simulation cycle}
\label{Algo2}
\end{algorithm}

\begin{equ}[]
\begin{adjustbox}{max width=.8\textwidth}
\parbox{\linewidth}{%
 \begin{flalign}
	{GM}_{R_{ij(t)}} &=\begin{cases}\left[{GM}^{+}_{ij(t)} \times {GM}^{-}_{ij(t)}\right]^{\frac {1}{2}}& \text{if ${C}^{+}_{ij(t)}> {C}^{-}_{ij(t)}$ or $\left({C}^{+}_{ij(t)} == {C}^{-}_{ij(t)} \mbox{ and } {GM}^{+}_{ij(t)}\geq {GM}^{-}_{ij(t)}\right)$}\\
-\left[{GM}^{+}_{ij(t)} \times {GM}^{-}_{ij(t)}\right]^{\frac {1}{2}} & \text{if ${C}^{+}_{ij(t)} < {C}^{-}_{ij(t)}$ or $\left({C}^{+}_{ij(t)} == {C}^{-}_{ij(t)} \mbox{ and } {GM}^{+}_{ij(t)} < {GM}^{-}_{ij(t)}\right)$} \label{eq:12}\end{cases}&&		
	\end{flalign}
 }
 \end{adjustbox}
 \begin{adjustbox}{max width=\textwidth}
\parbox{\linewidth}{%
  \begin{flalign}
		{GM}^{+}_{ij(t)} &= \left({\Scale[2]\prod}_{k=0}^{\left(\left|a_{i(t)}\right| - 1\right)}	\left({\Scale[2]\prod}_{\left(\forall m : a^{m}_{j} \neg \perp\!\!\!\perp a^{k}_{i}(t) \mbox{ and } W_{{a^{k}_{i}a^{m}_{j}}_{(t)}} \geq 0 \right) } \left( W_{{a^{k}_{i}a^{m}_{j}}_{(t)}} \right) \right)^{\frac {1}{{C}^{+}_{ij(t)}}}\right)^{\frac {1}{\left|a_{i(t)}\right|}} \mbox{, where  }&&\nonumber\\
		{C}^{+}_{ij(t)} &= count\left(m : a^{m}_{j} \neg \perp\!\!\!\perp a^{k}_{i}(t) \mbox{ and } W_{{a^{k}_{i}a^{m}_{j}}_{(t)}} \geq 0 \right) \label{eq:10} &&\\
		{GM}^{-}_{ij(t)} &= \left({\Scale[2]\prod}_{k=0}^{\left(\left|a_{i(t)}\right| - 1\right)}	\left({\Scale[2]\prod}_{ \left(\forall m : a^{m}_{j} \neg \perp\!\!\!\perp a^{k}_{i}(t) \mbox{ and } W_{{a^{k}_{i}a^{m}_{j}}_{(t)}} < 0 \right) } abs\left( W_{{a^{k}_{i}a^{m}_{j}}_{(t)}} \right) \right)^{\frac {1}{{C}^{-}_{ij(t)}}}\right)^{\frac {1}{\left|a_{i(t)}\right|}} \mbox{, where  }&&\nonumber\\	
		{C}^{-}_{ij(t)} &= count\left( m : a^{m}_{j} \neg \perp\!\!\!\perp a^{k}_{i}(t) \mbox{ and } W_{{a^{k}_{i}a^{m}_{j}}_{(t)}} < 0 \right) \label{eq:11}		
	\end{flalign}
 }
 \end{adjustbox}
  \caption{\textbf{Calculating geometric mean of all the relationship strengths of links between mutually related agent types at time $t$}} 
  \small  ${GM}^{+}_{ij(t)}$ and ${GM}^{-}_{ij(t)}$ denotes the geometric mean of the positive and negative relationship strengths, respectively for the links between $i^{th}$ and $j^{th}$ type agents at time $t$. ${C}^{+}_{ij(t)}$ and ${C}^{-}_{ij(t)}$ have been considered to denote the count of positive and negative relationship strengths, respectively, for the links between $i^{th}$ and $j^{th}$ type agents at time $t$. 
\medskip
\hrule
\end{equ}
\par The framework is formalised for utilising empirical data as inputs for initialising agents of each agent type to simulate social system scenarios in different contexts for analysing the dominant factors in the influence networks of the agents impacting the relevant outcomes. The geometric means ($GMs$) (Equation \ref{eq:12}) of relationship strengths between the agent types throughout the cycles in the simulation can be utilised for such analysis of the contextual influence networks. The agent types whose behaviour can be directly modulated by the policymakers; for example, agent types representing public or private institutions or groups can be selected for analysing their $GMs$ using the curve fitting technique. Curve fitting for this purpose can be done using the methodology for the Akima spline curve \citep{akima1970new} because it can largely reduce the impacts of outliers, especially when there are limited data points. The Akima spline curves can then be utilised to generate Akima spline curves of the slopes of the geometric mean curves. These slope curves of contextual agent types can give qualitative insight into the temporal trends of the impacts on the corresponding agent types in consideration. This analysis can enable policymakers and social scientists to identify the relationships having dominant influences on the fallouts of the existing policies for attuning the policies to fetch desired outcomes.

\section{Test Case Demonstration}
Using the framework described in the previous subsection, we simulated a period of 10 years of the education system scenario of rural West Bengal to analyse the influence networks prevalent during that time period and highlight its correlation with the available empirical data. For this purpose, we utilised the data from the Annual Status of Education Reports (ASER) \citep{ASER}. It is the largest citizen-led survey in India by an autonomous body within the Pratham Foundation network and is also the only annual source of information on children’s learning outcomes available in India since 2009. Private, government-aided and government schools in the rural areas across the districts of West Bengal have been considered in these surveys. Annual survey reports based upon a similar set of metrics for an effective comparative analysis regarding estimates of children’s enrolment and basic learning levels are available from 2014, 2016, and 2018 within the 10 years of 2009 to 2018 before the disruptive period of the COVID-19 pandemic started. We considered six agent types in the simulation model which are very central to the education system scenario - i) Girls, ii) Boys, iii) Mothers, iv) Fathers, v) Schools, and vi) Teachers. Based on the survey of simulation platforms in \cite{kravari2015survey}, we opted for using the Anylogic simulation platform as the suitable one for this study. We used the Personal Learning Edition of Anylogic, which is free for students and had the functionalities required for this study.

\begin{table}[]
	\centering
	\begin{adjustbox}{width=\textwidth}
		\begin{tabular}{|c|c|c|}
			\hline
			\textbf{agent type} & \textbf{Initial Population} & \textbf{Change with time}                                                                                                                                              \\ \hline
			Girls and Boys       & 1000                  & \begin{tabular}[c]{@{}c@{}}Populated from father and mother pairs \\ and starts with age 0\end{tabular}                                                               \\ \hline
			Teachers   & 200                & Teacher leaves the environment after 65 years, and new teacher arrives                                                                                       \\ \hline
			Mothers    & 1000               & \begin{tabular}[c]{@{}c@{}}Leaves the scenario after the fixed age of expiry for them and \\ are renewed by Girls who turn Mothers after 20 years age\end{tabular} \\ \hline
			Fathers    & 1000               & \begin{tabular}[c]{@{}c@{}}Leaves the scenario after the fixed age of expiry for them and \\ are renewed by Girls who turn Mothers after 20 years age\end{tabular} \\ \hline
			Schools    & 10                 & Remains unchanged*                                                                                                                                             \\ \hline
		\end{tabular}
	\end{adjustbox}
\captionof{table}{\textbf{Agent population distribution at startup\\ (*the population of schools remains unchanged, analogous to how the number of such institutions in real scenarios generally does not change rapidly)}} 
\small \justify{At simulation startup, the modelled scenario is nominally populated with six agent types comprising 1000 mothers, 1000 fathers, 10 schools, 200 teachers (20 teachers per school) and 1000 children. Children comprised of boys and girls as per the sex ratio prevailing at that time \citep[pp. 18]{national2022population} spawned from mothers and fathers based upon Algorithm \ref{Algo1}. Based on the contextual rural education scenario of West Bengal, the agents representing boys and girls shall grow and become eligible to transition to fathers and mothers for forming form father-mother connected pairs only after they have at least attained the age of $21$ and $20$ years, respectively. Keeping in mind the rural context of West Bengal, we have intuitively configured the scenario such that the age of the female is at least around $5$ years less than that of the male in a father-mother connected pair. The fathers and mothers would remain active in the scenario based on the average life-expectancy data of rural West Bengal \citep{lifeexpect} of $69.1$ and $71.3$ years for males and females, respectively. Even though the life expectancy data will not likely affect the education outcomes during the 10-year period of interest, we have considered them to make the artificial society more analogous to reality.}
\medskip
\hrule
\label{tab:3population}
\end{table}

\par The distributions of agent types at start-up are given in Table \ref{tab:3population}. The values of the agent's intrinsic attributes $(R)$ and relationship strengths $(W)$ of links between the related agents have been based on analytical interpretation of the available survey data. The quality of the fetched information directly depends on the level of detail available in the survey reports. The attributes of all the agents of each type are initialised with values based on the analysis of information from the data provided in ASER Survey Report 2009 \citep{ASER2009}, Gender Inequality Index \citep{gii}, Sex Ratio data \citep{national2022population} and crude birth rate \citep{cbr}. For initialisation, based on the data available for the period (2009 to 2010), the sex ratio for the scenario has been 0.941, and the gender inequality index in the rural context of 2009 has been 0.6. We considered the crude birth rate instead of the population growth rate to replicate the real demographic dynamics because we did not consider the mortality rate during that period. The average crude birthrate per 1000 inhabitants for the observation period has been approximately 15.83 for West Bengal for the period from 2010 to 2017 \citep[p.36]{cbr}. 

\par For the simulation scenario, we have specifically considered only the set of parents who had their first child born in 2009 so that in 2014, 2016 and 2018, the children grow up to belong to the required assessment age groups in the simulation scenario as per the available empirical data. During the simulation, each iterative step or simulation cycle has been considered to be one year. Children (boys and girls) born in 2009 are initialised based upon the offspring breeding algorithm (Algorithm \ref{Algo1}). The starting time, $t=0$ of this simulation, represents the year 2009. The year gap between the birth of each child in a family has been intuitively set as 2, 3 and 4 years for parents having 4, 3 and 2 children, respectively, based upon the rationale that parents wishing for more children tend to have a lesser gap between birth of their offspring. The gender of teachers has not been considered, and they have been considered as a gender-neutral agent type in the scenario who serve to teach in the schools. They are initialised with random ages and are assigned a superannuation age. When the teachers attain the superannuation age, they are removed from the scenario. The vacancies are filled by newly spawned teachers whose attributes are assigned values that are within the range of those of the existing teachers present in the scenario at that time.

\par Illustration of how information for the initialisation of the modelled scenario has been inferred from 2009 ASER survey data is shown in Table \ref{tab:4aser}a and \ref{tab:4aser}b that demonstrates the rationale of the school-self relationship strength ($W$) and corresponding intrinsic attribute ($R$) from the available survey data. Similarly, the initialisation of the values for the rest of the attributes has been set as per the rationale illustrated in Table \ref{tab:5rationale}. An illustration of tuples of intrinsic attributes and mutual relationship strengths for each agent type at time $t$ is shown in Table \ref{tab:6TuplesWeights}. The year-wise percentage of children with basic learning outcomes and the $CV$ values calculated at startup for all agent types are given in Table \ref{tab:7outcome} and Table \ref{tab:8cv}, respectively. The comparison of simulated results of the boys and girls having their $CV$ values set to $0.01$ with the inferred information from ASER survey data is shown in Table \ref{tab:10simulationandtraining}. Comparison of survey report data and simulated results with the changes in the $CV$ values for each agent type one at a time is shown in Table \ref{tab:9comparison}.

\begin{table}[]
\begin{tabular}{ccccc}
\cline{1-2} \cline{4-5}
\multicolumn{1}{|c|}{\textbf{\begin{tabular}[c]{@{}c@{}}Water and \\ Toilet facilities\end{tabular}}} & \multicolumn{1}{c|}{\textbf{\begin{tabular}[c]{@{}c@{}}Percentage \\ of schools\end{tabular}}} & \multicolumn{1}{c|}{} & \multicolumn{1}{c|}{\textbf{\begin{tabular}[c]{@{}c@{}}Mid-day \\ Meals\end{tabular}}} & \multicolumn{1}{c|}{\textbf{\begin{tabular}[c]{@{}c@{}}Percentage of\\ shools\end{tabular}}} \\ \cline{1-2} \cline{4-5} 
\multicolumn{1}{|c|}{Not Present} & \multicolumn{1}{c|}{9.5} & \multicolumn{1}{c|}{} & \multicolumn{1}{c|}{Provided} & \multicolumn{1}{c|}{63} \\ \cline{1-2} \cline{4-5} 
\multicolumn{1}{|c|}{\begin{tabular}[c]{@{}c@{}}Present but not\\ usable\end{tabular}} & \multicolumn{1}{c|}{16.2} & \multicolumn{1}{c|}{} & \multicolumn{1}{c|}{Not Provided} & \multicolumn{1}{c|}{37} \\ \cline{1-2} \cline{4-5} 
\multicolumn{1}{|c|}{\begin{tabular}[c]{@{}c@{}}Present and \\ usable\end{tabular}} & \multicolumn{1}{c|}{74.3} &  & \multicolumn{2}{c}{(b)} \\ \cline{1-2}
\multicolumn{2}{c}{(a)} & \multicolumn{1}{l}{} & \multicolumn{1}{l}{} & \multicolumn{1}{l}{} \\
\multicolumn{1}{l}{} & \multicolumn{1}{l}{} & \multicolumn{1}{l}{} & \multicolumn{1}{l}{} & \multicolumn{1}{l}{} \\ \hline
\multicolumn{2}{|c|}{\textbf{\begin{tabular}[c]{@{}c@{}}School's self intrinsic \\ capability and relationship \\strength parameter subdivisions\end{tabular}}} & \multicolumn{3}{c|}{\textbf{\begin{tabular}[c]{@{}c@{}}Range fed to the random number \\ generator function available in \\ Anylogic to generate \\ corresponding values for \\ assigning to the schools\end{tabular}}} \\ \hline
\multicolumn{2}{|c|}{3.515\% (9.5\% of 37\%)} & \multicolumn{3}{c|}{\begin{tabular}[c]{@{}c@{}}(0 ,0.31) \\ (lowest value range is assigned)\end{tabular}} \\ \hline
\multicolumn{2}{|c|}{5.994\% (16.2\% of 37\%)} & \multicolumn{3}{c|}{(0.31,0. 44)} \\ \hline
\multicolumn{2}{|c|}{27.491\% (74.3\% of 37\%)} & \multicolumn{3}{c|}{(0.44, 0.54)} \\ \hline
\multicolumn{2}{|c|}{5.985\% (9.5\% of 63\%)} & \multicolumn{3}{c|}{(0.54,0.70)} \\ \hline
\multicolumn{2}{|c|}{10.206\% (16.2\% of 63\%)} & \multicolumn{3}{c|}{(0.70, 0.92)} \\ \hline
\multicolumn{2}{|c|}{46.809\% (74.3\% of 63\%)} & \multicolumn{3}{c|}{\begin{tabular}[c]{@{}c@{}}(0.92,1) \\ (highest value range is assigned)\end{tabular}} \\ \hline
\multicolumn{4}{c}{(c)} & 
\end{tabular}
\captionof{table}{Illustration of how initial input information is rationalised from ASER 2009 Survey Report \citep{ASER2009} with an example of initial value settings of School self-relation attributes} 
\small \justify{School-self relationship strength has been estimated based on the survey data for mid-day meal service and quality and water \& toilet facilities (as these can be referred to as the condition of its infrastructure and logistics). Classification of schools is made such that the percentage of schools in which midday meals were available, and facilities for good hygiene were present are assigned higher values for their intrinsic attributes and relationship strengths. Classification of schools is first done on the basis of midday meal services $\text{(}63\% \text{ and } 37\%\text{)}$ then further subdivided into finer subdivisions based on available hygienic facilities $\text{(}9.5\%\text{,} 16.2\% \text{ and } 74.3\%\text{)}$. As per the framework design, the school-self intrinsic attribute ($R$) and corresponding relationship strength ($W$) are initialised to the same sub-ranges of random values between $0$ to $1$ based on the classification of subdivisions as per the inferred information from the available empirical data. The subdivision percentages of schools are assigned random values for both the intrinsic attributes and corresponding relationship strengths for the initial data setting as illustrated in Table \ref{tab:4aser}c to maintain an analogy with reality. The exact values assigned to the subdivisions are not crucial here because the simulation results depend on the relative values of the agents rather than their explicit values.}
\medskip
\hrule
\label{tab:4aser}
\end{table}

\begin{sidewaystable*}[]
\centering
\begin{adjustbox}{width=19.5cm,height=6cm}
     \begin{tabular}{ccccc}
\cline{1-2} \cline{4-5}
\multicolumn{1}{|c|}{Attributes}        & \multicolumn{1}{c|}{Survey data used for initialisation}                       & \multicolumn{1}{c|}{} & \multicolumn{1}{c|}{Attributes}          & \multicolumn{1}{c|}{Survey data used for initialisation}                   \\ \cline{1-2} \cline{4-5} 
\multicolumn{1}{|c|}{SchoolOtherSchool} & \multicolumn{1}{c|}{Improvement from previous year}                            & \multicolumn{1}{c|}{} & \multicolumn{1}{c|}{TeacherSchool}       & \multicolumn{1}{c|}{Average \% of teacher's attendance}                    \\ \cline{1-2} \cline{4-5} 
\multicolumn{1}{|c|}{SchoolTeacher}     & \multicolumn{1}{c|}{Teacher’s Attendance}                                      & \multicolumn{1}{c|}{} & \multicolumn{1}{c|}{TeacherOtherTeacher} & \multicolumn{1}{c|}{Average \% of teacher's attendance}                    \\ \cline{1-2} \cline{4-5} 
\multicolumn{1}{|c|}{SchoolFather}      & \multicolumn{1}{c|}{Children’s Attendance}                                     & \multicolumn{1}{c|}{} & \multicolumn{1}{c|}{TeacherSelf}         & \multicolumn{1}{c|}{Average \% of teacher's attendance}                    \\ \cline{1-2} \cline{4-5} 
\multicolumn{1}{|c|}{SchoolSelf}        & \multicolumn{1}{c|}{Mid-day meal provision and (Water and Toilet Facilities )} & \multicolumn{1}{c|}{} & \multicolumn{1}{c|}{TeacherFather}       & \multicolumn{1}{c|}{Child learning level and (Children’s Attendance)}      \\ \cline{1-2} \cline{4-5} 
\multicolumn{1}{|c|}{SchoolBoy}         & \multicolumn{1}{c|}{Child learning level and (Children’s Attendance)}          & \multicolumn{1}{c|}{} & \multicolumn{1}{c|}{TeacherMother}       & \multicolumn{1}{c|}{Child learning level and (Children’s Attendance)}      \\ \cline{1-2} \cline{4-5} 
\multicolumn{1}{|c|}{SchoolGirl}        & \multicolumn{1}{c|}{Child learning level and (Children’s Attendance)}          & \multicolumn{1}{c|}{} & \multicolumn{1}{c|}{TeacherBoy}          & \multicolumn{1}{c|}{Child learning level and (Children’s Attendance)}      \\ \cline{1-2} \cline{4-5} 
\multicolumn{1}{|c|}{SchoolMother}      & \multicolumn{1}{c|}{Children’s Attendance}                                     & \multicolumn{1}{c|}{} & \multicolumn{1}{c|}{TeacherGirl}         & \multicolumn{1}{c|}{Child learning level and (Children’s Attendance)}      \\ \cline{1-2} \cline{4-5} 
\multicolumn{2}{c}{(a) School's initial data strategy table}                                                             &                       & \multicolumn{2}{c}{(b) Teacher's initial data strategy table}                                                         \\
\multicolumn{1}{l}{}                    & \multicolumn{1}{l}{}                                                           & \multicolumn{1}{l}{}  & \multicolumn{1}{l}{}                     & \multicolumn{1}{l}{}                                                       \\ \cline{1-2} \cline{4-5} 
\multicolumn{1}{|c|}{Attributes}        & \multicolumn{1}{c|}{Survey data used for initialisation}                       & \multicolumn{1}{c|}{} & \multicolumn{1}{c|}{Attributes}          & \multicolumn{1}{c|}{Survey data used for initialisation}                   \\ \cline{1-2} \cline{4-5} 
\multicolumn{1}{|c|}{MotherSelf}        & \multicolumn{1}{c|}{Mother's schooling level}                                  & \multicolumn{1}{c|}{} & \multicolumn{1}{c|}{FatherSelf}          & \multicolumn{1}{c|}{Father's schooling level}                              \\ \cline{1-2} \cline{4-5} 
\multicolumn{1}{|c|}{MotherOtherMother} & \multicolumn{1}{c|}{MotherGirl}                                                & \multicolumn{1}{c|}{} & \multicolumn{1}{c|}{FatherOtherFather}   & \multicolumn{1}{c|}{FatherBoy}                                             \\ \cline{1-2} \cline{4-5} 
\multicolumn{1}{|c|}{MotherSchool}      & \multicolumn{1}{c|}{Mid-day meal provision}                                    & \multicolumn{1}{c|}{} & \multicolumn{1}{c|}{FatherSchool}        & \multicolumn{1}{c|}{Mid-day meal provision}                                \\ \cline{1-2} \cline{4-5} 
\multicolumn{1}{|c|}{MotherTeacher}     & \multicolumn{1}{c|}{average teacher attendance}                                & \multicolumn{1}{c|}{} & \multicolumn{1}{c|}{FatherTeacher}       & \multicolumn{1}{c|}{Average \% of Teachers Attending}                      \\ \cline{1-2} \cline{4-5} 
\multicolumn{1}{|c|}{MotherBoy}         & \multicolumn{1}{c|}{Gender inequality Index and (Boy schooling)}               & \multicolumn{1}{c|}{} & \multicolumn{1}{c|}{FatherBoy}           & \multicolumn{1}{c|}{Gender inequality Index and (Boy schooling)}           \\ \cline{1-2} \cline{4-5} 
\multicolumn{1}{|c|}{MotherGirl}        & \multicolumn{1}{c|}{Gender inequality Index and (Girl schooling)}              & \multicolumn{1}{c|}{} & \multicolumn{1}{c|}{FatherGirl}          & \multicolumn{1}{c|}{Gender inequality Index and (Girl schooling)}          \\ \cline{1-2} \cline{4-5} 
\multicolumn{1}{|c|}{MotherFather}      & \multicolumn{1}{c|}{Gender Inequality Index}                                   & \multicolumn{1}{c|}{} & \multicolumn{1}{c|}{FatherMother}        & \multicolumn{1}{c|}{Gender Inequality Index}                               \\ \cline{1-2} \cline{4-5} 
\multicolumn{1}{|c|}{MotherGrandMother} & \multicolumn{1}{c|}{random(0.85,1)}                                            & \multicolumn{1}{c|}{} & \multicolumn{1}{c|}{FatherGrandMother}   & \multicolumn{1}{c|}{random(0.85,1)}                                        \\ \cline{1-2} \cline{4-5} 
\multicolumn{1}{|c|}{MotherGrandFather} & \multicolumn{1}{c|}{random(0.85,1)}                                            & \multicolumn{1}{c|}{} & \multicolumn{1}{c|}{FatherGrandFather}   & \multicolumn{1}{c|}{random(0.85,1)}                                        \\ \cline{1-2} \cline{4-5} 
\multicolumn{2}{c}{(a) Mother's initial data strategy table}                                                             &                       & \multicolumn{2}{c}{(b) Father's initial data strategy table}                                                          \\
\multicolumn{1}{l}{}                    & \multicolumn{1}{l}{}                                                           & \multicolumn{1}{l}{}  & \multicolumn{1}{l}{}                     & \multicolumn{1}{l}{}                                         \\ \cline{1-2} \cline{4-5} 
\multicolumn{1}{|c|}{Attributes}        & \multicolumn{1}{c|}{Inherit as per Algorithm \ref{Algo1}}                       & \multicolumn{1}{c|}{} & \multicolumn{1}{c|}{Attributes}          & \multicolumn{1}{c|}{Inherit as per Algorithm \ref{Algo1}}                   \\ \cline{1-2} \cline{4-5}              

\multicolumn{1}{|c|}{GirlSelf}          & \multicolumn{1}{c|}{inherit(MotherSelf, FatherSelf)}                           & \multicolumn{1}{c|}{} & \multicolumn{1}{c|}{BoySelf}             & \multicolumn{1}{c|}{inherit(MotherSelf, FatherSelf)}                               \\ \cline{1-2} \cline{4-5} 
\multicolumn{1}{|c|}{GirlSchool}        & \multicolumn{1}{c|}{inherit(MotherSchool, FatherSchool)}                       & \multicolumn{1}{c|}{} & \multicolumn{1}{c|}{BoySchool}           & \multicolumn{1}{c|}{inherit(MotherSchool, FatherSchool)}                    \\ \cline{1-2} \cline{4-5} 
\multicolumn{1}{|c|}{GirlTeacher}       & \multicolumn{1}{c|}{inherit(MotherTeacher, FatherTeacher)}                     & \multicolumn{1}{c|}{} & \multicolumn{1}{c|}{BoyTeacher}          & \multicolumn{1}{c|}{inherit(MotherTeacher, FatherTeacher)}           \\ \cline{1-2} \cline{4-5} 
\multicolumn{1}{|c|}{GirlBoy}           & \multicolumn{1}{c|}{inherit(MotherBoy, FatherBoy)}                             & \multicolumn{1}{c|}{} & \multicolumn{1}{c|}{BoyBoy}              & \multicolumn{1}{c|}{inherit(MotherBoy, FatherBoy)}         \\ \cline{1-2} \cline{4-5} 
\multicolumn{1}{|c|}{GirlGirl}          & \multicolumn{1}{c|}{inherit(MotherGirl, FatherGirl)}                           & \multicolumn{1}{c|}{} & \multicolumn{1}{c|}{BoyGirl}             & \multicolumn{1}{c|}{inherit(MotherGirl, FatherGirl)}                               \\ \cline{1-2} \cline{4-5} 
\multicolumn{1}{|c|}{GirlFather}        & \multicolumn{1}{c|}{inherit(MotherGrandFather, FatherGrandFather)}             & \multicolumn{1}{c|}{} & \multicolumn{1}{c|}{BoyFather}           & \multicolumn{1}{c|}{inherit(MotherGrandFather, FatherGrandFather)}                                        \\ \cline{1-2} \cline{4-5} 
\multicolumn{1}{|c|}{GirlMother}        & \multicolumn{1}{c|}{inherit(MotherGrandMother, FatherGrandMother)}             & \multicolumn{1}{c|}{} & \multicolumn{1}{c|}{BoyMother}           & \multicolumn{1}{c|}{inherit(MotherGrandMother, FatherGrandMother)}                                        \\ \cline{1-2} \cline{4-5} 
\multicolumn{2}{c}{(a) Girl's initial data strategy table}                                                             &                       & \multicolumn{2}{c}{(b) Boy's initial data strategy table}                                                          \\
                      
\end{tabular}
\end{adjustbox}
\caption{\small\textbf{Rationale of deriving data for the initialisation of agent types at startup}} 
\small \justify{The rationale of initialisation of the agent types at startup makes an intuitive assumption that bonding between grandfathers, grandmothers and their children, fathers, and mothers in the scenario are generally strong. Due to this, the attributes, denoting their intrinsic attributes and corresponding relationship strengths regarding each other, has been considered to be random values of higher ranges between $0.85$ to $1$.}
\label{tab:5rationale}    
\medskip
\hrule
\end{sidewaystable*}

\begin{sidewaystable*}[]
\centering
        \begin{adjustbox}{width=19.5cm,height=2.5cm}
		\begin{tabular}{|c|c|c|c|c|c|c|c|c|c|}
			\hline
			\cline{2-10} 
			& \textbf{Self ($\sigma$)}                                 & \multicolumn{2}{c|}{\textbf{Mother ($m$)}}                          & \multicolumn{2}{c|}{\textbf{Father ($f$)}}                          & \textbf{Girl ($g$)}                            & \textbf{Boy ($b$)}                             & \textbf{Teacher ($t$)}                         & \textbf{School ($s$)}                          \\ \hline
			\textbf{Mothers ($m$)} & {$(R_{m\sigma},W_{m\sigma(t)})$} & \multicolumn{2}{c|}{{$(R_{mm},\{W_{mm(t)},...\})$}} & \textbf{Spouse}                   & \textbf{Fellow Fathers}                           & {$(R_{mg},\{W_{mg(t)},...\})$} & {$(R_{mb},\{W_{mb(t)},...\})$} & {$(R_{mt},\{W_{mt(t)},...\})$} & {$(R_{ms},\{W_{ms(t)},...\})$} \\ \cline{5-6}
			&                                                 & \multicolumn{2}{c|}{}                                      & $(R_{mf},\{W_{mf(t)},...\})$            & $(R_{mf_{o}},\{W_{mf_{o}(t)},...\})$            &                                       &                                       &                                       &                                       \\ \hline
			\textbf{Fathers ($f$)} & {$(R_{f\sigma},W_{f\sigma(t)})$} & \textbf{Spouse}                   & \textbf{Fellow Mothers       }                    & \multicolumn{2}{c|}{{$(R_{ff},\{W_{ff(t)},...\})$}} & {$(R_{fg},\{W_{fg(t)},...\})$} & {$(R_{fb},\{W_{fb(t)},...\})$} & {$(R_{ft},\{W_{ft(t)},...\})$} & {$(R_{fs},\{W_{fs(t)},...\})$} \\ \cline{3-4}
			&                                                 & $(R_{fm},\{W_{fm(t)},...\})$            & $(R_{fm_{o}},\{W_{fm_{o}(t)},...\})$            & \multicolumn{2}{c|}{}                                      &                                       &                                       &                                       &                                       \\ \hline
			\textbf{Girl ($g$)}                     & $(R_{g\sigma},W_{g\sigma(t)})$                  & \multicolumn{2}{c|}{$(R_{gm},W_{gm(t)})$}                  & \multicolumn{2}{c|}{$(R_{gf},W_{gf(t)})$}                  & $(R_{gg},\{W_{gg(t)},...\})$                  & $(R_{gb},\{W_{gb(t)},...\})$                  & $(R_{gt},\{W_{gt(t)},...\})$                  & $(R_{gs},W_{gs(t)})$                  \\ \hline
			\textbf{Boy ($b$)}                      & $(R_{b\sigma},W_{b\sigma(t)})$                  & \multicolumn{2}{c|}{$(R_{bm},W_{bm(t)})$}                  & \multicolumn{2}{c|}{$(R_{bf},W_{bf(t)})$}                  & $(R_{bg},\{W_{bg(t)},...\})$                  & $(R_{bb},\{W_{bb(t)},...\})$                  & $(R_{bt},\{W_{bt(t)},...\})$                  & $(R_{bs},W_{bs(t)})$                  \\ \hline
			\textbf{Teacher ($t$)}                  & $(R_{t\sigma},W_{t\sigma(t)})$                  & \multicolumn{2}{c|}{$(R_{tm},\{W_{tm(t)},...\})$}                  & \multicolumn{2}{c|}{$(R_{tf},\{W_{tf(t)},...\})$}                  & $(R_{tg},\{W_{tg(t)},,...\})$                  & $(R_{tb},\{W_{tb(t)},...\})$                  & $(R_{tt},\{W_{tt(t)},...\})$                  & $(R_{ts},\{W_{ts(t)},...\})$                  \\ \hline
			\textbf{School ($s$)}                   & $(R_{s\sigma},W_{s\sigma(t)})$                  & \multicolumn{2}{c|}{$(R_{sm},\{W_{sm(t)},...\})$}                  & \multicolumn{2}{c|}{$(R_{sf},\{W_{sf(t)},...\})$}                  & $(R_{sg},\{W_{sg(t)},...\})$                  & $(R_{sb},\{W_{sb(t)},...\})$                  & $(R_{st},\{W_{st(t)},...\})$                  & $(R_{ss},\{W_{ss(t)},...\})$                  \\ \hline
		\end{tabular}
	\end{adjustbox}
 \medskip
	\caption{\small\textbf{Tuples of intrinsic attributes and mutual relationship strengths for each agent type at time $t$}} 
 \small \justify{Every agent of all agent types in the scenario has its total capability value calculated as per our conceptualised framework based on the corresponding tuples of attributes for each agent type. Each agent of all agent types possesses unique relationship strengths (single value for one-to-one links and a list of values for one-to-many links). The tuples of intrinsic attributes and mutual relationship strengths for each agent type at time $t$ have been symbolically illustrated in this table.}
\label{tab:6TuplesWeights}
\medskip
\hrule            
\end{sidewaystable*}

\begin{table}[]
\begin{subtable}{1\linewidth}
\centering
        \begin{adjustbox}{width=\textwidth}
	\begin{tabular}{|c|c|c|c|}
		\hline
		\textbf{Percentage of children}                                                                             & \textbf{\begin{tabular}[c]{@{}c@{}}2014 \\ (of Std. I)\end{tabular}} & \textbf{\begin{tabular}[c]{@{}c@{}}2016 \\ (of Std. I,II \& III)\end{tabular}} & \textbf{\begin{tabular}[c]{@{}c@{}}2018 \\ (of Std. I,II, III \& IV)\end{tabular}} \\ \hline
		Can read Std. II level texts                                                      & 9.1                                                         & 16.5                                                                  & 18.2                                                                      \\ \hline
		Can perform basic division                                                       & 2.1                                                         & 11.76                                                                 & 12.67                                                                     \\ \hline
		\begin{tabular}[c]{@{}c@{}}Aggregate having \\basic learning outcomes\end{tabular} & 5.6                                                         & 14.13                                                                 & 15.43                                                                     \\ \hline
	\end{tabular}
    \end{adjustbox}
     \caption{Year-wise \% of children who have achieved the basic learning outcomes}
\end{subtable}%

\vspace{0.5cm}
\begin{subtable}{1\linewidth}
        \begin{tabular}{|l|l|l|}
		\hline
		\textbf{\begin{tabular}[c]{@{}l@{}}Children of 8 to 10 years old in 2018\end{tabular}} & \textbf{\% of Boys} & \textbf{\% of Girls} \\ \hline
		Can read Std. II texts                                                                  & 35.2 & 39.3  \\ \hline
		\begin{tabular}[c]{@{}l@{}}Can perform basic division\end{tabular}             & 17.6 & 18.6  \\ \hline
		Aggregate having basic learning outcomes                                                                    & 26.4 & 28.95 \\ \hline
	\end{tabular}
\caption{Extracted data for age and gender-based percentage of children who achieved the expected basic learning outcomes in 2018}
\end{subtable}%
\caption{Year-wise \% of children with basic learning outcomes}
\small \justify{As the age-grade distribution is uneven across 2014, 2016, and 2018, we took up the average value of reading and the arithmetic ability. We took the average learning outcome values of children in Std. I for 2014 (considering all children with a maximum age of 5 at that time), in Std. I, II \& III for 2016 (considering all children with a maximum age of 7 at that time), in Std. I, II, III \& IV for 2018 (considering all children with a maximum age of 9 at that time).}
\medskip
\hrule
\label{tab:7outcome}
\end{table}

\begin{table}[]
\begin{subtable}{1\linewidth}
\centering
        \begin{adjustbox}{width=\textwidth}
	\begin{tabular}{|l|l|l|l|l|l|l|}
		\hline
		\textbf{agent type}      & \textbf{Boy}  & \textbf{Girl} & \textbf{Mother} & \textbf{Father} & \textbf{School} & \textbf{Teacher} \\ \hline
		\textbf{Threshold}  & 0.859 & 0.861 & 0.801  & 0.828  & 0.761  & 0.937   \\ \hline
	\end{tabular}
 \end{adjustbox}
\caption{Threshold values for all agent types as calculated using Equation \ref{eq:threshold} at startup in the present scenario}
\end{subtable}%
\vspace{0.5cm}
\begin{subtable}{1\linewidth}
        \begin{adjustbox}{width=\textwidth}
	\begin{tabular}{|l|l|l|l|l|l|l|}
		\hline
		\textbf{agent type}      & \textbf{Boy}  & \textbf{Girl} & \textbf{Mother} & \textbf{Father} & \textbf{School} & \textbf{Teacher} \\ \hline
		\textbf{$CV$}  & 0.092 & 0.086 & 0.079  & 0.102  & 0.398  & 0.007   \\ \hline
	\end{tabular}
 \end{adjustbox}
\end{subtable}%
\caption{$CV$ values for all agent types as calculated at startup}
\small\justify{The $CV$ value for each agent type in the scenario is initialised based on the calculation of the coefficient of variability of the initialised total capability values of their corresponding agent population as per Equation \ref{eq:mad}.}
\medskip
\hrule
\label{tab:8cv}
\end{table}

\begin{sidewaystable*}[]
	\centering
        \begin{adjustbox}{width=19.5cm,height=2.5cm}
		\begin{tabular}{|c|c|c|cccccccccccc|}
			\hline
			\multirow{3}{*}{Year} & \multirow{3}{*}{\begin{tabular}[c]{@{}c@{}}Aggregate \% of students having\\ basic learning outcomes as per\\ analysis from ASER survey data\end{tabular}} & \multirow{3}{*}{\begin{tabular}[c]{@{}c@{}}Simulated results in \%\\ without modifying any\\ agent type change constant\end{tabular}} & \multicolumn{12}{c|}{\begin{tabular}[c]{@{}c@{}}Simulated results in \% having basic learning/ outcomes with $CV_{i}$ value for one agent type\\ set to 0.01 and 1 while keeping the initially calculated values of other agent types unchanged\end{tabular}}                                                                                                                                               \\ \cline{4-15} 
			&                                                                                            &                                                                                                                                    & \multicolumn{2}{c|}{Boys}                                 & \multicolumn{2}{c|}{Girls}                                & \multicolumn{2}{c|}{Mother}                               & \multicolumn{2}{c|}{Father}                               & \multicolumn{2}{c|}{Schools}                              & \multicolumn{2}{c|}{Teachers}        \\ \cline{4-15} 
			&                                                                                            &                                                                                                                                    & \multicolumn{1}{c|}{0.01}   & \multicolumn{1}{c|}{1}      & \multicolumn{1}{c|}{0.01}   & \multicolumn{1}{c|}{1}      & \multicolumn{1}{c|}{0.01}   & \multicolumn{1}{c|}{1}      & \multicolumn{1}{c|}{0.01}   & \multicolumn{1}{c|}{1}      & \multicolumn{1}{c|}{0.01}   & \multicolumn{1}{c|}{1}      & \multicolumn{1}{c|}{0.01}   & 1      \\ \hline
			2014                  & 5.6                                                                                        & 30.27                                                                                                                              & \multicolumn{1}{c|}{23.077} & \multicolumn{1}{c|}{27.872} & \multicolumn{1}{c|}{18.082} & \multicolumn{1}{c|}{24.975} & \multicolumn{1}{c|}{30.27}  & \multicolumn{1}{c|}{30.27}  & \multicolumn{1}{c|}{30.27}  & \multicolumn{1}{c|}{30.27}  & \multicolumn{1}{c|}{26.573} & \multicolumn{1}{c|}{28.871} & \multicolumn{1}{c|}{30.27}  & 30.17  \\ \hline
			2016                  & 14.13                                                                                      & 32.468                                                                                                                             & \multicolumn{1}{c|}{26.374} & \multicolumn{1}{c|}{20.679} & \multicolumn{1}{c|}{20.879} & \multicolumn{1}{c|}{15.385} & \multicolumn{1}{c|}{32.468} & \multicolumn{1}{c|}{32.468} & \multicolumn{1}{c|}{32.468} & \multicolumn{1}{c|}{32.468} & \multicolumn{1}{c|}{29.77}  & \multicolumn{1}{c|}{30.569} & \multicolumn{1}{c|}{32.468} & 31.768 \\ \hline
			2018                  & 15.43                                                                                      & 18.777                                                                                                                             & \multicolumn{1}{c|}{17.467} & \multicolumn{1}{c|}{8.297}  & \multicolumn{1}{c|}{17.991} & \multicolumn{1}{c|}{11.965} & \multicolumn{1}{c|}{19.039} & \multicolumn{1}{c|}{17.991} & \multicolumn{1}{c|}{19.651} & \multicolumn{1}{c|}{19.039} & \multicolumn{1}{c|}{23.406} & \multicolumn{1}{c|}{19.738} & \multicolumn{1}{c|}{18.777} & 18.603 \\ \hline
			2018 (Boys)           & 26.4                                                                                       & 21.947                                                                                                                             & \multicolumn{1}{c|}{14.695} & \multicolumn{1}{c|}{4.389}  & \multicolumn{1}{c|}{21.949} & \multicolumn{1}{c|}{21.947} & \multicolumn{1}{c|}{22.137} & \multicolumn{1}{c|}{21.374} & \multicolumn{1}{c|}{22.901} & \multicolumn{1}{c|}{22.328} & \multicolumn{1}{c|}{21.756} & \multicolumn{1}{c|}{22.519} & \multicolumn{1}{c|}{21.947} & 22.137 \\ \hline
			2018 (Girls)          & 28.95                                                                                      & 20                                                                                                                                 & \multicolumn{1}{c|}{25}     & \multicolumn{1}{c|}{15}     & \multicolumn{1}{c|}{19}     & \multicolumn{1}{c|}{4}      & \multicolumn{1}{c|}{21}     & \multicolumn{1}{c|}{19}     & \multicolumn{1}{c|}{21}     & \multicolumn{1}{c|}{21}     & \multicolumn{1}{c|}{32}     & \multicolumn{1}{c|}{22}     & \multicolumn{1}{c|}{20}     & 20     \\ \hline
		\end{tabular}
	\end{adjustbox} 
	\caption{Comparison between the survey report data and simulated results with the changes in the $CV$ values for each agent type one at a time} 
 \small\justify{The $CV$ values are used to tune values of the attributes of the agents in the simulation to match the contextual dynamics in the real scenario. To find a suitable $CV$ value, we started checking by assigning a low value of ($0.01$) as the $CV$ of each agent type one at a time while keeping the initially calculated values for other agent types unchanged and simulated the scenario. We conducted the same exercise again by assigning a high value of ($1$) as the $CV$ for each agent type, keeping the initially calculated values of other agent types unchanged. The simulated results for corresponding low and high $CV$ values are given in Table \ref{tab:9comparison}. We observed that changes in the $CV$ values for boys and girls have the most significant impact on the simulated learning outcome results. This is logical because the learning outcome results directly pertain to the capabilities of the children ( boys and girls), and changes in their $CV$ values has the highest impact on their evolution of relationship strengths based on the $decay()$ and $growth()$ functions resulting in the highest impacts on their learning outcomes. Among the other agent types, the changes in the $CV$ value for schools had the most significant impact on the results. After considerable experimentation for tuning the $CV$ values of different agent types, we found that the simulated results can substantially replicate the real scenario when we set the $CV$ values for both boys and girls as $0.01$ while keeping the initially calculated $CV$ values using Equation \ref{eq:mad} for other agent types unchanged. Intuitively, this tuning makes sense because the results to be validated belong to the outcomes of the boys and girls who were spawned with approximated values inherited from the intrinsic attributes and relationship strengths from their parents. This led to a further approximation of their $CV$ values. Through the experimentation of the $CV$ values, they act as the attuning parameters in the framework to contextualise and establish an analogy with the actual scenario.} 
\medskip
\hrule
\label{tab:9comparison}
\end{sidewaystable*}

\par The minimum age for children attending school has been considered as five years, as per the ASER reports. We compared the results of the simulation of our modelled scenario over a period of ten years, starting from 2009, with the information analysed from ASER report data for 2014 \citep{ASER2014}, 2016 \citep{ASER2016} and 2018 \citep{ASER2018} (survey data for rural West Bengal for 2015 and 2017 is not available). The tables giving year-wise student learning outcome data are given in Fig \ref{fig:2}, \ref{fig:3} and \ref{fig:4} of the supplementary information. Additional data with age-wise and gender-wise classification for reading and arithmetic ability has been given in the ASER report 2018 (Figure \ref{fig:5} of the supplementary information).

\begin{table}[]
\centering
        \begin{tabular}{|c|c|c|}
		\hline \textbf{Year}
		& \textbf{\% ASER Survey Data} & \textbf{Simulated Result} \\ \hline
		2014         & 5.6              & 10.39           \\ \hline
		2016         & 14.13            & 14.486          \\ \hline
		2018         & 15.43            & 15.109           \\ \hline
		2018 (Boys)  & 26.4             & 14.695          \\ \hline
		2018 (Girls) & 28.95            & 20             \\ \hline
	\end{tabular}
 \caption{Comparison of real data and simulated results with $CV= 0.01$ for both boys and girls } 
 \small \justify{ Even though the simulated results resemble the actual pattern over the ten years in consideration, an observable deviation with respect to 2018 age and gender-based data can be explained by analysing the survey data. In the survey report, data given for children in 2018 is between 8 and 10 years of age, whereas, in our simulation scenario setting, results are based only on children between ages 8 and 9 years. In 2018, as per the survey, data shown in Fig \ref{fig:2}, 17\% of Std. III, 54.9\% of Std. IV, and 31.1\% of Std. V students were 10 years old. Evidently, a considerable share of students who were 10 years old, in general, will tend to have learnt more than the younger ones and shall possess greater ability for Std. II-level text reading and operation of arithmetic division than that of the ones younger to them.}
\medskip
\hrule
\label{tab:10simulationandtraining}
\end{table}

\begin{table}[]
\centering
\begin{tabular}{|c|c|c|c|}
\hline
\textbf{Running Academic Year} & \textbf{2013-14} & \textbf{2014-15} & \textbf{2015-16} \\ \hline
\textbf{\begin{tabular}[c]{@{}c@{}}Percentage of teachers\\ who received training in the \\ previous academic year\end{tabular}} & 23.1 & 16.56 & 10.12 \\ \hline
\end{tabular}
\caption{Percentage Distribution of Teachers of all Schools (Including Government, Private Aided and Private Unaided Schools) in West Bengal Received In-Service Training during Previous Academic Year}
\medskip
\hrule
\label{tab:11simulationandtraining}
\end{table}
 
\par
\begin{figure}[]
\begin{minipage}{.49\textwidth}
	\begin{subfigure}{\textwidth}
		\centering
		\includegraphics[width=6.5cm,height=6.7cm]{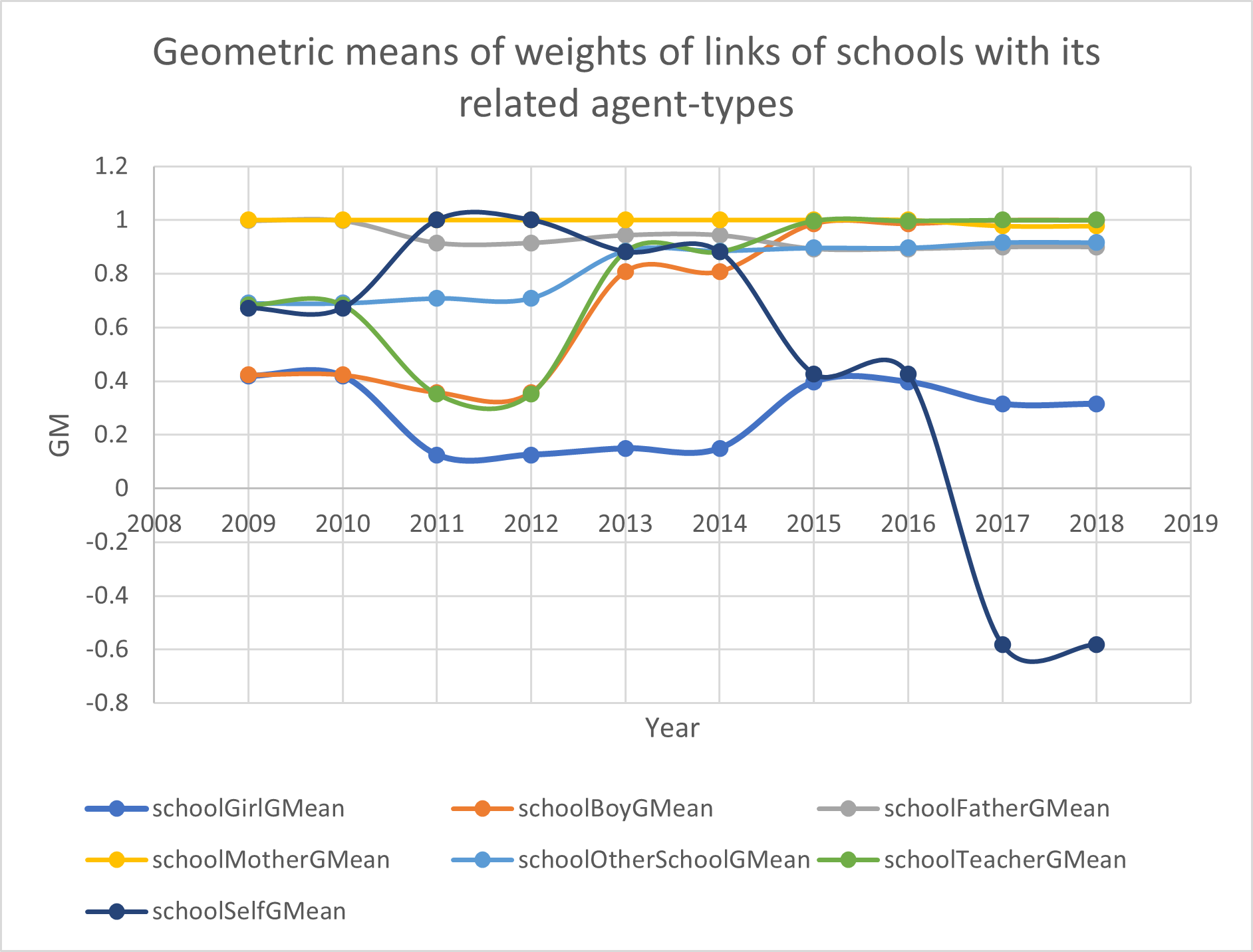}  
		\caption{Akima spline curves of $GM$s of relationship strengths of links of schools with related agent types}
		\label{fig:61}
	\end{subfigure}%
 \end{minipage}
	\hspace{.01\textwidth}
 \begin{minipage}{.49\textwidth}
	\begin{subfigure}{\textwidth}
		\centering
		\includegraphics[width=6.5cm,height=6.7cm]{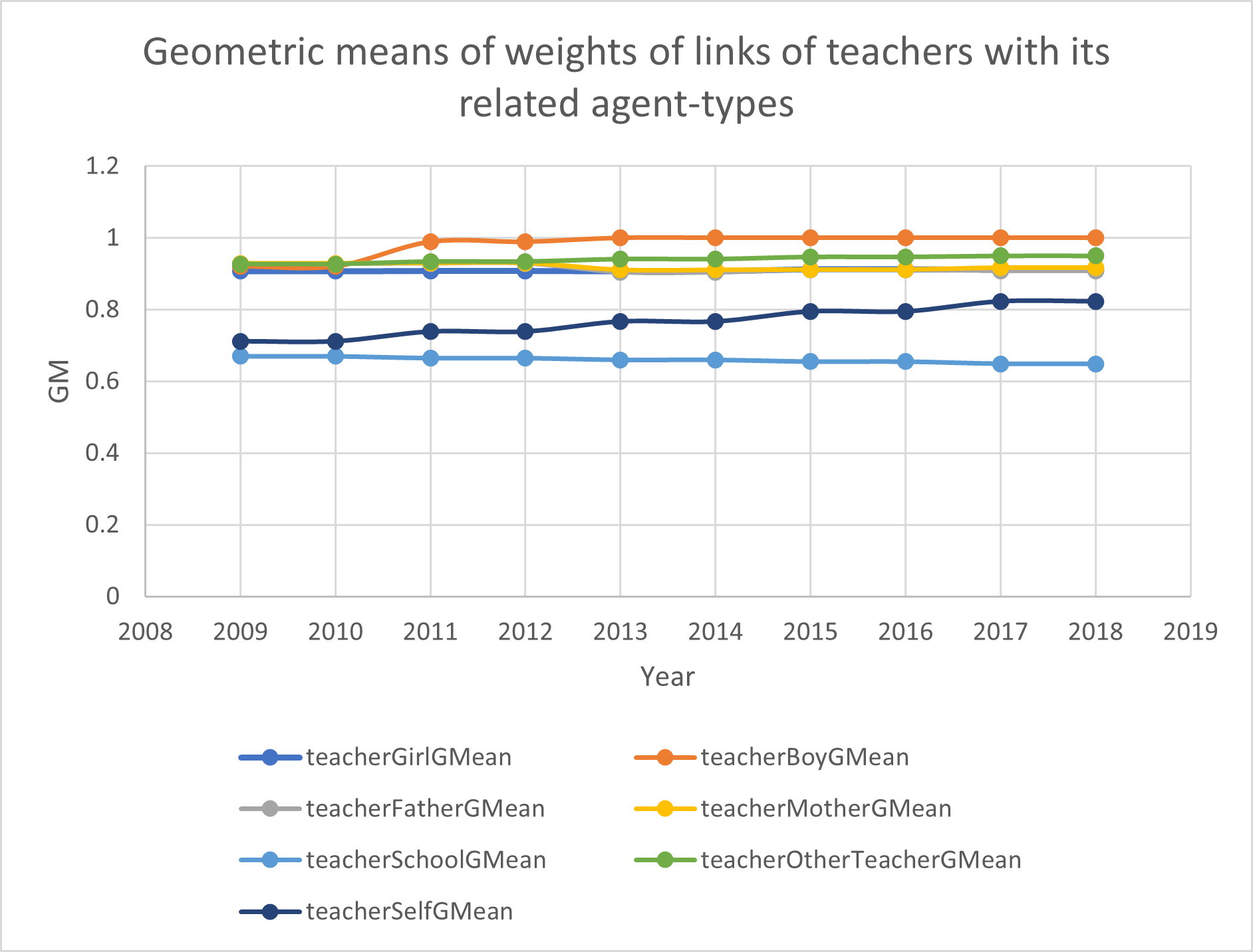} 
		\caption{Akima spline curves of $GM$s of relationship strengths of links of teachers with related agent types}
		\label{fig:62}
	\end{subfigure}
 \end{minipage}
\begin{minipage}{.49\textwidth}
	\begin{subfigure}{\textwidth}
		\centering
		\includegraphics[width=6.5cm,height=6.7cm]{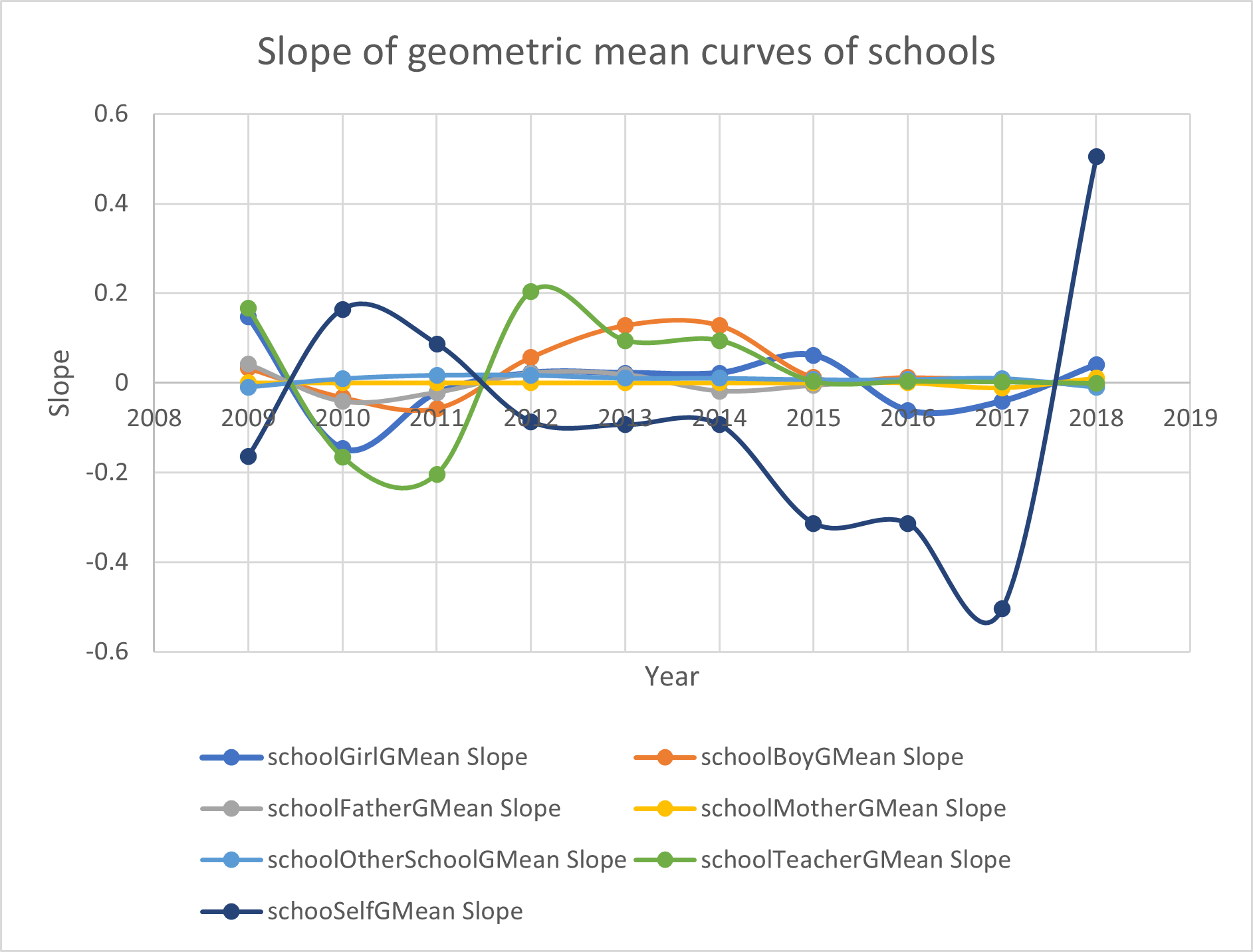}  
		\caption{Akima spline curves of slopes of the $GM$s of schools}
		\label{fig:71}
	\end{subfigure}%
 \end{minipage}
	\hspace{.01\textwidth}
 \begin{minipage}{.49\textwidth}
	\begin{subfigure}{\textwidth}
		\centering
		\includegraphics[width=6.5cm,height=6.7cm]{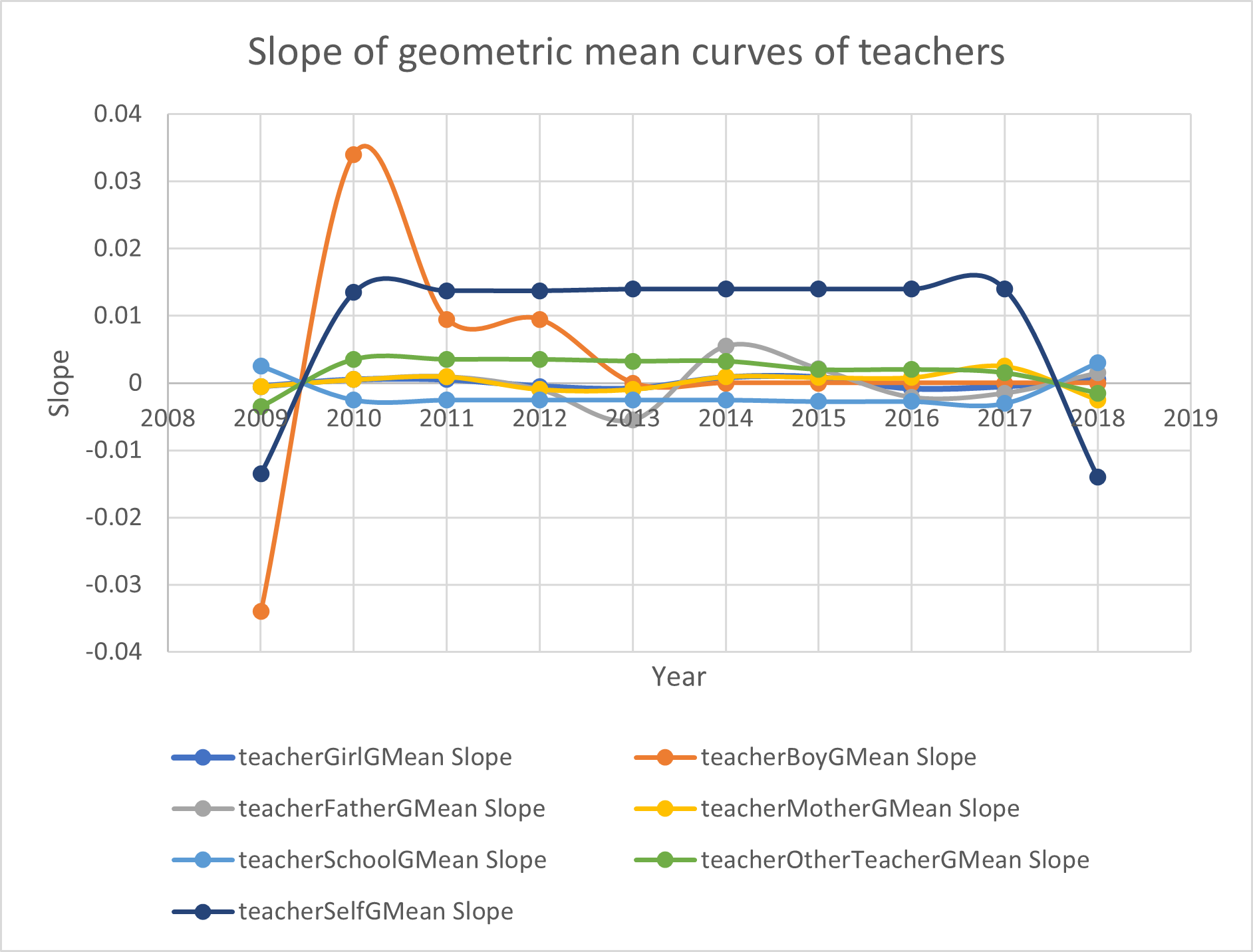} 
		\caption{Akima spline curves of slopes of the $GM$s of teachers}
		\label{fig:72}
	\end{subfigure}
 \end{minipage}
	\caption{Charts with the plots of the $GM$ curves of the contextual agent types and the slopes of the Geometric Mean curves}
 \small \justify{The $GM$ of relationship strengths between schools is denoted as schoolSchoolGMean, whereas schoolSelfGMean represents $GM$ of the self-relationship strength reflecting its self intrinsic attribute or infrastructural quality. The $GM$ values for teachers have been named with a similar rationale, where teacherSelfGMean represents the GM of the teachers' self-intrinsic attributes in the scenario. We utilised the Akima spline curves to plot the $GM$s in Figures \ref{fig:61} and \ref{fig:62} and plotted Akima spline curves for the slopes of the $GM$ curves in Figures \ref{fig:71} and \ref{fig:72} for further analysis.}
\hrule
\end{figure}

 From the perspective of policymakers, schools and teachers are the directly accessible tangible links through their policies, which can be utilised to bring about any desired change in the context of the education system by adapting the policies. To identify how the influences of the schools and teachers have been impacting the learning outcomes across the considered observation period, we have plotted the geometric means ($GM$s) of the relationship strengths of teachers and schools based on Equations \ref{eq:10}, \ref{eq:11} and \ref{eq:12}. We used the curve fitting technique using Akima spline curves to plot the $GM$s in Figures \ref{fig:61} and \ref{fig:62} and the slopes of the $GM$ curves in Figures \ref{fig:71} and \ref{fig:72}. We can observe that there has been a steep decline in teacherSelfGMean, representing teachers' self-capability since 2017. We also find that there has been a steep rise in schoolSelfGMean, which has represented schools' infrastructural capabilities since 2017. From the ASER surveys, we observe that even though there has been an improvement in learning outcomes between 2014 and 2016, there is nearly no improvement in learning outcomes between 2016 and 2018. Correlating these facts, we can ascertain that notwithstanding any positive impacts exerted by other related agents, a teacher's teaching ability has been the most crucial factor influencing the learning outcomes of the children in this simulated scenario. 
 
\par To verify the qualitative status of the teachers during the time period selected for the simulation scenario from empirical data, we checked the national survey regarding elementary education in India \citep{statistics2015elementary}. We found that the number of teachers who received in-service training has been steadily declining in West Bengal. The percentage of teachers who have received training in the previous academic year has been shown in Table \ref{tab:11simulationandtraining}. Evidently, the teachers' training in the previous academic year is likely to show its results in the academic year following the training year. Furthermore, this data regarding teachers' training includes schools in both rural and urban areas, suggesting the fact that the rural scenario could be even worse in comparison to the urban places where professional careers tend to be more competitive. The available information regarding teachers' training also supports our simulation result analysis, wherein the teachers' capability has been observed to be declining sharply after an initial increasing trend over the same time period.

\par Regarding the quality of primary education in rural West Bengal, we have found from earlier surveys in \cite{jalan2010low} that even though government incentives like  Mid-day Meals (MDMs) in primary schools may help increase the enrolment percentage of children in schools, they did not affect the learning outcomes of the children. Irrespective of variation in household wealth, $40\%$ of the households in the surveys reported MDMs to have been disrupting their children's studies or having no impact on learning outcomes. The surveys also highlighted that the training of teachers had a huge impact on the learning outcomes of the children. The extensive study in \cite{matter2005attracting} also upholds a teacher's teaching ability as the pivotal factor influencing the learning outcomes of students. All these studies correlate with the findings from our simulation result analysis, wherein we find that irrespective of other developments, a teacher's self-capability is the most important factor impacting the learning outcomes of children. We can also correlate this fact with the overall appalling scenario of learning outcomes below $15\%$ over the 10-year period considered in this study. The survey data in \cite{statistics2015elementary} highlights that in 2015-16, $19.3\%$ of the teachers in primary schools in West Bengal (including rural and urban areas) are contractual teachers, out of which only $16.27\%$ of them are professionally trained teachers, and only $58.82\%$ of the regular teachers were professionally trained. Such an overall shortage of trained teachers in West Bengal can be directly linked to the very low learning outcomes of children.

\par In the context of the Indian education scenario in general, it has also been pointed out in the study in \cite{batra2017quality} that, post-mid-1990s, there has been a focus on increasing access to schooling in the Indian education scenario, subsequently leading to an increasing requirement of teachers that had to be fulfilled. However, the study highlights that the degrading quality of teachers has been found to be responsible for the poor quality of education despite the huge amounts invested in ‘motivating’ a cadre of ‘unmotivated’ teachers. This finding in the study \citep{batra2017quality} also supports the consideration of each individual agent's self-intrinsic attributes in our framework design. On analysis of our simulation results for the considered scenario, we can infer that the self-capability of teachers stemming from heterogeneous intrinsic aspects, which can also be impacted by external factors, such as professional training, is a pivotal factor influencing the learning outcomes of children. We found that the impact of teachers' influence on students can positively or negatively offset the impacts of other contextual factors. Hence, we comprehend that modulating the policies to ensure that only capable teachers are recruited in the schools can help the children achieve the desired learning outcomes.

\section{Discussion and conclusions}
Building upon existing works in system modelling, social sciences, life sciences and behavioural psychologies, we accomplished our research aims by conceptualising a multi-agent system design that shows promise to answer the question, 'Why?', for the deviations in policy outcomes for the non-linear societal systems where the principle of superposition theorem does not hold good. Our framework for simulating social system scenarios can account for the intrinsic heterogeneities and time-varying degrees of cooperation and conflicts between the contextual actors. Through the simulation and analysis of a scenario, we can gain insight into the historical dynamics of the scenario and probable future trends. Our framework incorporates a novel mechanism to integrate intrinsic heterogeneities, external influences and corresponding feedback. 

\par  Our framework design based on multi-agent system provides a reliable approach for simulating social system scenarios that can help in gaining qualitative insights utilising the analyses of prevalent influence networks of interrelated actors based on available relevant empirical data. Such analyses can help in effective and efficient designs of region-specific contextual policies. As a test case, we have considered simulating the rural education scenario of West Bengal over a 10-year period. Even though the available data for the scenario had limited details, we were able to construct the artificial society analogous to reality and analyse the influence networks in the scenario, utilising the simulation results to identify the key factors that have been impacting the learning outcomes of children.

\par The framework can be used to model social system scenarios of varied temporal geo-politico-cultural contexts. Quality data from extensive longitudinal in-depth surveys in future would enable us to establish a closer analogy to real scenarios. Iterative surveys having common metrics for assessing policy outcomes with innovative questionnaires to emphasise the qualitative aspects alongside the quantitative ones regarding different relevant actors corresponding to specific policies would be a step forward in this direction. Although this model design has a holistic view of a scenario, the effects on the ecological environment, resource constraints, and economic feasibility are yet to be considered. For example, in the test case scenario presented in this study, a mechanism needs to be developed to consider how the infrastructure and logistic development for schools can affect the environmental sustainability and quality of life of the people. A mechanism to account for the effects of inward and outward population migration, which are more predominant in urban regions, can also be considered to be incorporated into the simulation scenario with the help of relevant data from detailed surveys. Our future work will focus on designing means to incorporate these aspects into the framework.

\clearpage
\backmatter

\bmhead{Supplementary information}
 Data snapshots from \cite{ASER2014,ASER2016,ASER2018} and initialisation tables 

\begin{figure}[!htb]
 	\begin{subfigure}{0.33\textwidth}
		\centering
		\includegraphics[width=1\linewidth, height=5.4cm]{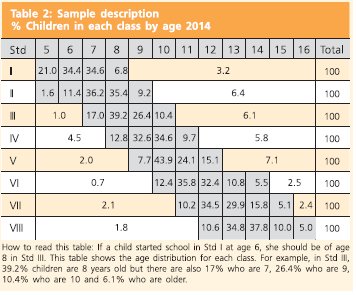}  
		\caption{2014}
		\label{fig:sub-first}
	\end{subfigure}%
	\begin{subfigure}{.33\textwidth}
		\centering
		\includegraphics[width=1\linewidth, height=5.4cm]{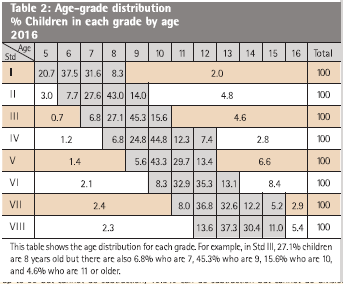}  
		\caption{2016}
		\label{fig:sub-second}
	\end{subfigure}%
	\begin{subfigure}{.33\textwidth}
		\centering
		\includegraphics[width=1\linewidth, height=5.4cm]{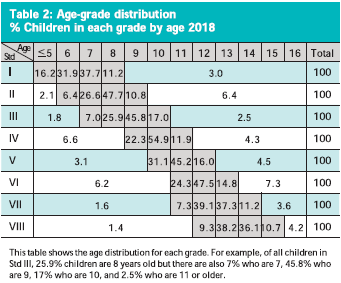}  
		\caption{2018}
		\label{fig:sub-third}
	\end{subfigure}
	\caption{Year-wise age-grade distribution \cite{ASER2014,ASER2016,ASER2018}}
	\label{fig:2}
\end{figure}

\begin{figure}[!htb]
	\begin{subfigure}{.33\textwidth}
		\centering
		\includegraphics[width=1\linewidth, height=5.2cm]{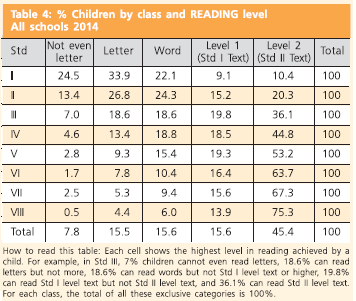}  
		\caption{2014}
		\label{fig:sub-first}
	\end{subfigure}%
	\begin{subfigure}{.33\textwidth}
		\centering
		\includegraphics[width=1\linewidth, height=5.2cm]{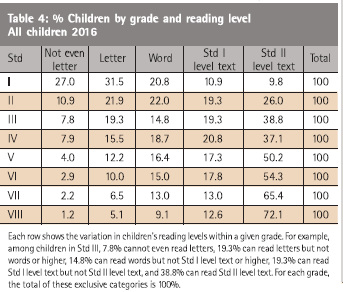}  
		\caption{2016}
		\label{fig:sub-second}
	\end{subfigure}%
	\begin{subfigure}{.33\textwidth}
		\centering
		\includegraphics[width=1\linewidth, height=5.2cm]{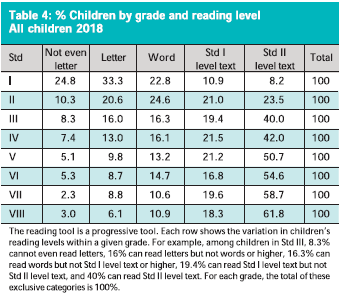}  
		\caption{2018}
		\label{fig:sub-third}
	\end{subfigure}
	\caption{Year-wise \% children by grade and reading level \cite{ASER2014,ASER2016,ASER2018}}
	\label{fig:3}
\end{figure}

\begin{figure}[!htb]
  	\begin{subfigure}{.33\textwidth}
		\centering
		\includegraphics[width=1\linewidth, height=5.4cm]{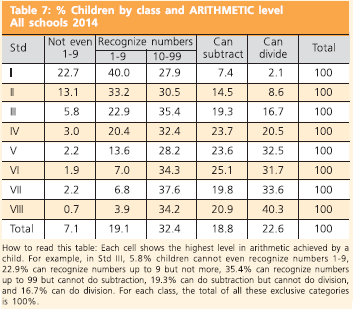}  
		\caption{2014}
		\label{fig:sub-first}
	\end{subfigure}%
	\begin{subfigure}{.33\textwidth}
		\centering
		\includegraphics[width=1\linewidth, height=5.4cm]{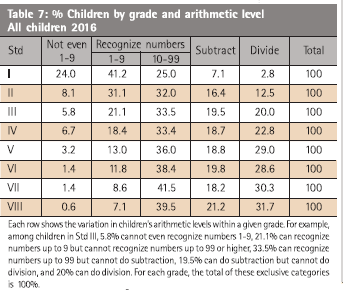}  
		\caption{2016}
		\label{fig:sub-second}
	\end{subfigure}%
	\begin{subfigure}{.33\textwidth}
		\centering
		\includegraphics[width=1\linewidth, height=5.4cm]{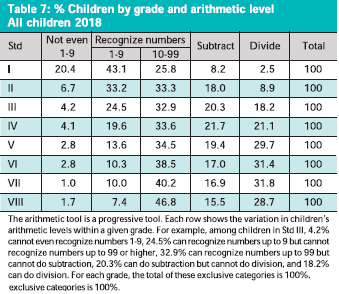}  
		\caption{2018}
		\label{fig:sub-third}
	\end{subfigure}
	\caption{Year-wise \% children by grade and arithmetic level \cite{ASER2014,ASER2016,ASER2018}}
	\label{fig:4}
	\centering
	\includegraphics[width=1\linewidth, height=3cm]{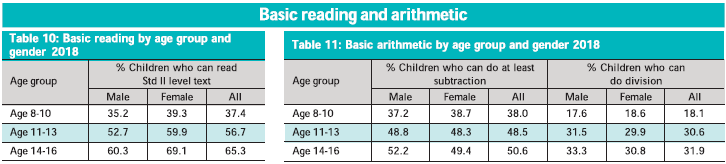}  
	\captionof{figure}{Age-wise and gender-wise basic reading and arithmetic learning outcomes \cite{ASER2018}}
	\label{fig:5}
\end{figure}
\clearpage

\begin{figure}[!htb]
  	\centering
	\includegraphics[width=1\linewidth, height=13cm]{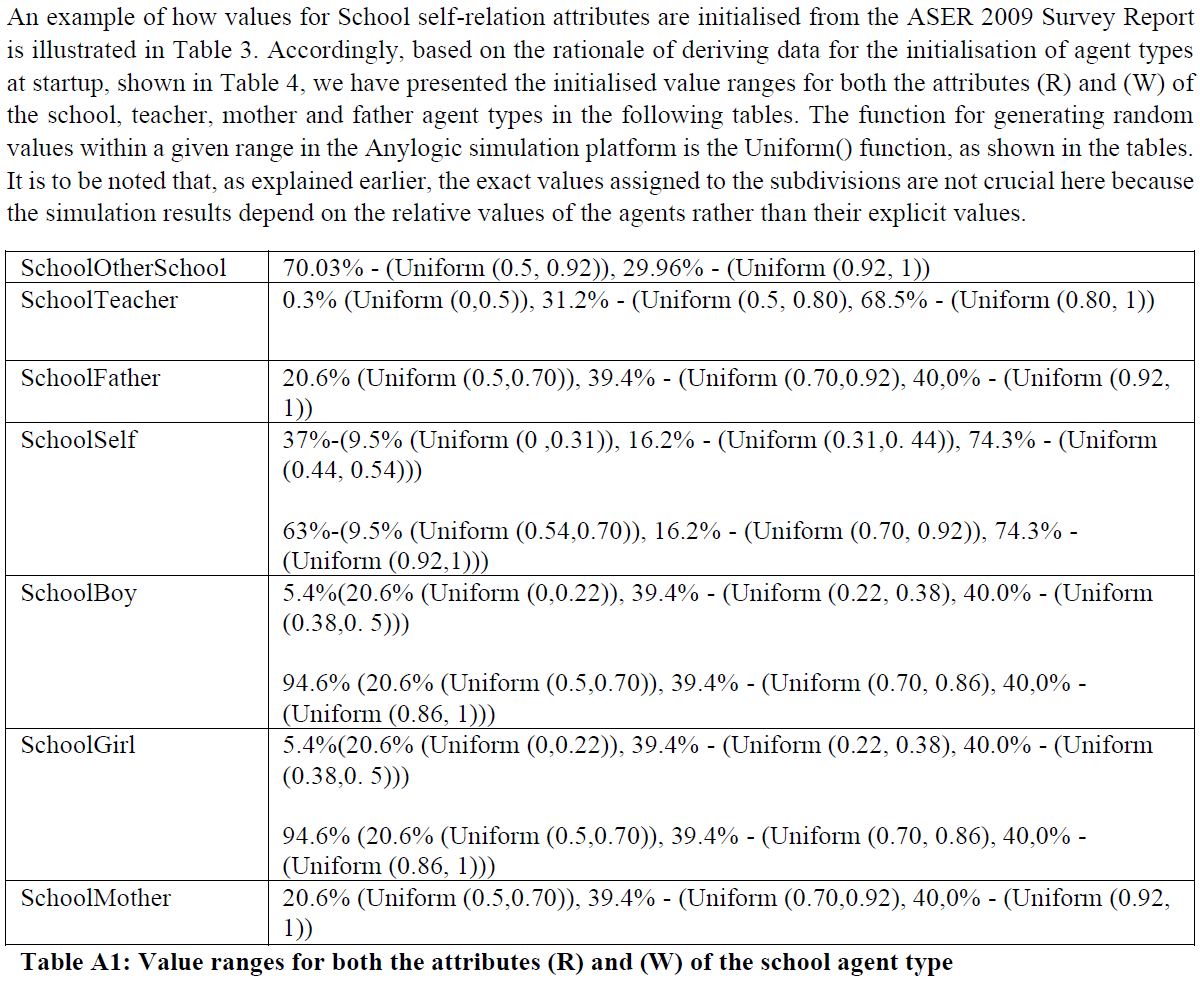}  
\end{figure}
\clearpage

\begin{figure}[!htb]
  	\centering
	\includegraphics[width=1\linewidth, height=20cm]{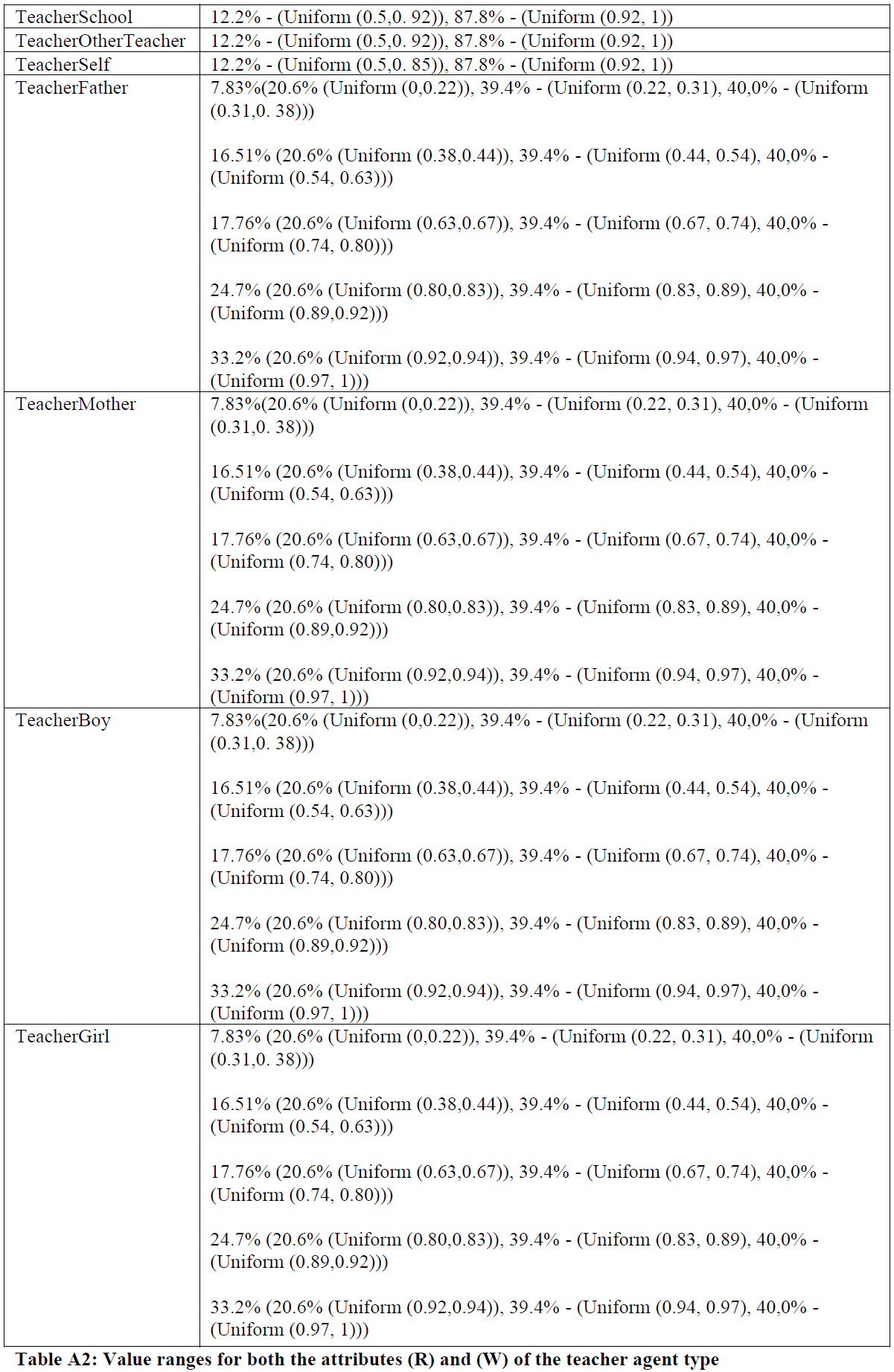}  
\end{figure}

\begin{figure}[!htb]
  	\centering
	\includegraphics[width=1\linewidth, height=7.5cm]{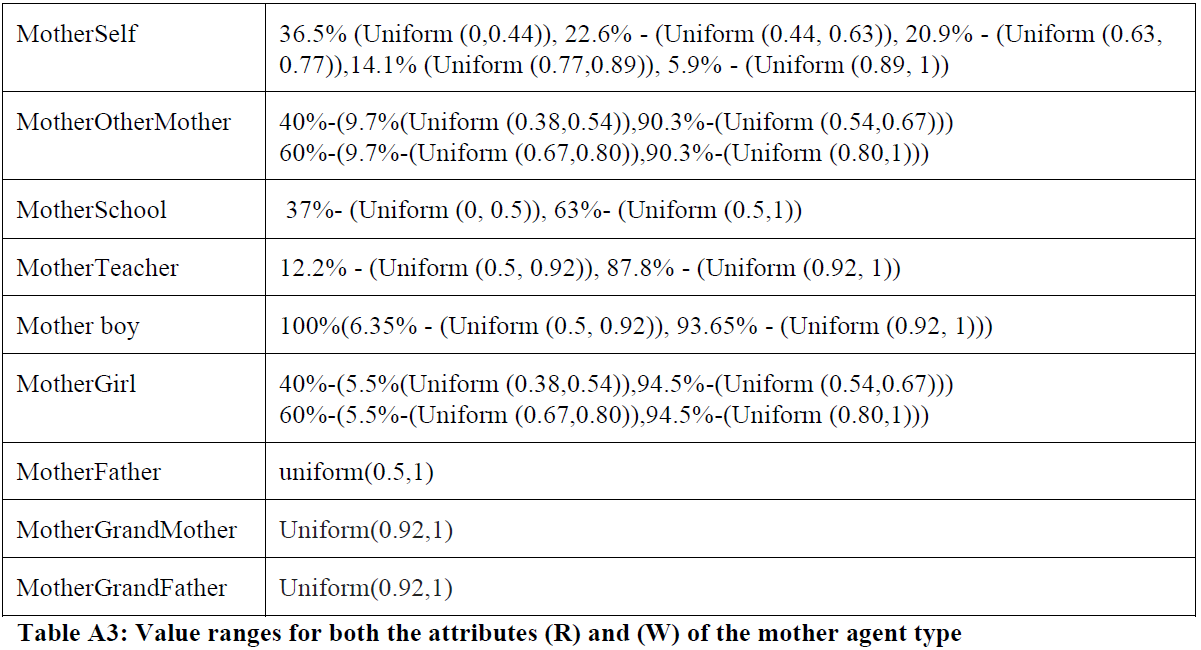}  
\end{figure}

\begin{figure}[!htb]
  	\centering
	\includegraphics[width=1\linewidth, height=7cm]{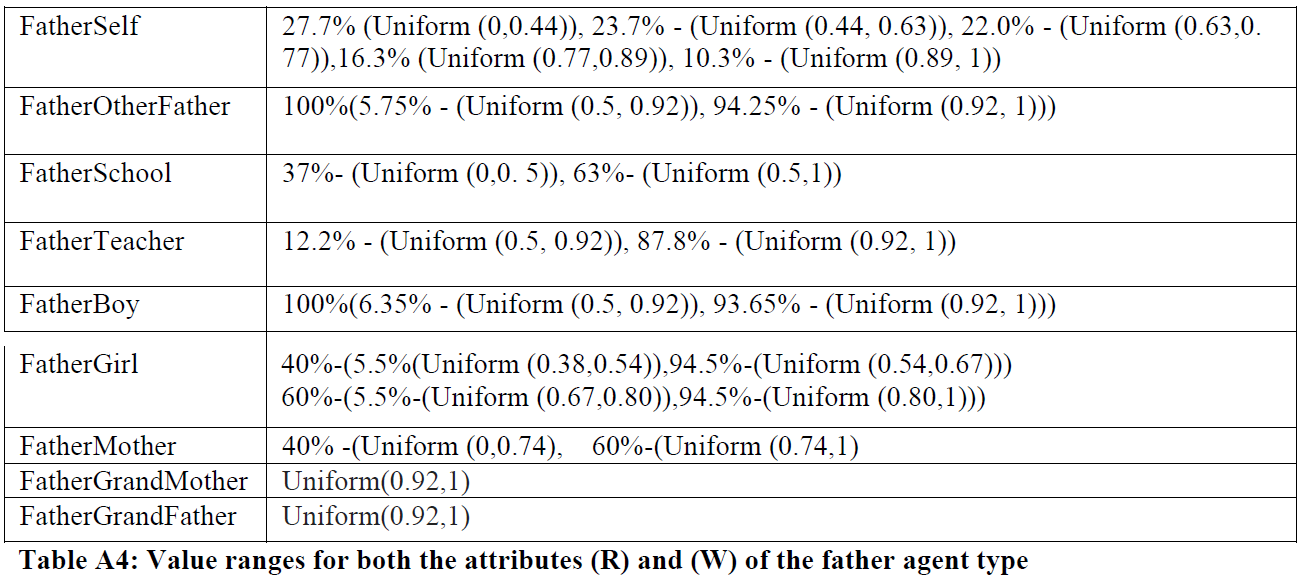}  
\end{figure}
\clearpage

\bibliography{sn-bibliography}

@article{davidsson2002mas,
  title={Agent based social simulation: A computer science view},
  author={Davidsson, Paul},
  journal={Journal of artificial societies and social simulation},
  volume={5},
  number={1},
  year={2002}
}

@book{cormen2022introduction,
  title={Introduction to algorithms},
  author={Cormen, Thomas H and Leiserson, Charles E and Rivest, Ronald L and Stein, Clifford},
  year={2022},
  publisher={MIT press}
}

@misc{national2022population,
  title={National Health Profile 2022},
  author={{Central Bureau of Health Intelligence}},
  journal={National Health Profile},
  year={2022}
}

@article{parsad2021tata,
  title={Tata Nano: Case of Repositioning},
  author={Parsad, Chandan and Prashar, Sanjeev and Sahay, Vinita S},
  journal={Vikalpa},
  volume={46},
  number={3},
  pages={177--187},
  year={2021},
  publisher={SAGE Publications, Sage India: New Delhi, India}
}

@incollection{nielsen2023people,
  title={A ‘People’s Car’Without a People? Mobility, Aspirations and Status in ‘New India’},
  author={Nielsen, Kenneth Bo and Wilhite, Harold},
  booktitle={Consumption, Sustainability and Everyday Life},
  pages={173--192},
  year={2023},
  publisher={Springer}
}

@incollection{ASER,
	title = {{ASER} {Survey}: {Annual} {Status} of {Education}},
	shorttitle = {{ASER} {Survey}},
	howpublished = {https://asercentre.org/aser-survey/},
	urldate = {2024-04-01},
        year = 2009,
	journal = {https://asercentre.org/},
}

@incollection{ASER2009,
	title = {{ASER} 2009 - {ASER}: {Annual} {Status} of {Education} {Report}},
	shorttitle = {{ASER} 2009 - {ASER}},
	howpublished = {https://asercentre.org/aser-2009/},
	urldate = {2024-04-01},
        year = 2010,
	journal = {https://asercentre.org/},
}

@incollection{ASER2014,
	title = {{ASER} 2014 - {ASER}: {Annual} {Status} of {Education} {Report}},
	shorttitle = {{ASER} 2014 - {ASER}},
	howpublished = {https://asercentre.org/aser-2014/},
	urldate = {2024-04-01},
        year = 2015,
	journal = {https://asercentre.org/},
}

@incollection{ASER2016,
	title = {{ASER} 2016 - {ASER}: {Annual} {Status} of {Education} {Report}},
	shorttitle = {{ASER} 2016 - {ASER}},
	howpublished = {https://asercentre.org/aser-2016/},
	urldate = {2024-04-01},
        year = 2017,
	journal = {https://asercentre.org/},
}

@incollection{ASER2018,
	title = {{ASER} 2018 - {ASER}: {Annual} {Status} of {Education} {Report}},
	shorttitle = {{ASER} 2018 - {ASER}},
	howpublished = {https://asercentre.org/aser-2018/},
	urldate = {2024-04-01},
        year = 2019,
	journal = {https://asercentre.org/},
}

@article{dt6,
  title={Dynamic systems, process and development},
  author={van Geert, Paul LC},
  journal={Human Development},
  volume={63},
  number={3-4},
  pages={153--179},
  year={2019},
  publisher={Karger Publishers}
}

@article{mad,
  title={Robust analogs to the coefficient of variation},
  author={Arachchige, Chandima NPG and Prendergast, Luke A and Staudte, Robert G},
  journal={Journal of Applied Statistics},
  volume={49},
  number={2},
  pages={268--290},
  year={2022},
  publisher={Taylor \& Francis}
}

@article{machine2019,
  title={A survey of optimization methods from a machine learning perspective},
  author={Sun, Shiliang and Cao, Zehui and Zhu, Han and Zhao, Jing},
  journal={IEEE transactions on cybernetics},
  volume={50},
  number={8},
  pages={3668--3681},
  year={2019},
  publisher={IEEE}
}

@book{gilbert2005simulation,
	title={Simulation for the social scientist},
	author={Gilbert, Nigel and Troitzsch, Klaus},
	year={2005},
	publisher={McGraw-Hill Education (UK)},
}

@book{jalan2010low,
  title={Low mean \& high variance: Quality of primary education in rural West Bengal},
  author={Jalan, Jyotsna and Panda, Jharna},
  year={2010},
  publisher={Centre for Studies in Social Sciences, Calcutta}
}

@book{batra2017quality,
  title={Quality of education and the poor: Constraints on learning},
  author={Batra, Poonam},
  year={2017},
  publisher={Springer}
}

@article{akima1970new,
  title={A new method of interpolation and smooth curve fitting based on local procedures},
  author={Akima, Hiroshi},
  journal={Journal of the ACM (JACM)},
  volume={17},
  number={4},
  pages={589--602},
  year={1970},
  publisher={ACM New York, NY, USA}
}

@book{statistics2015elementary,
  title={Elementary education in India progress towards UEE},
  author={STATISTICS, FLASH},
  publisher={New Delhi: National University of Education Planning and Administration},
  year={2015}
}

@book{matter2005attracting,
  title={Attracting, developing and retaining effective teachers},
  author={Matter, Teachers},
  publisher={Education and Training Policy},
  year={2005}
}

@incollection{lifeexpect,
	title={Average Life Expectancy, Press Information Bureau },
	year={2020},
	howpublished={https://pib.gov.in/PressReleseDetail.aspx?\\PRID=1606209},
}

@incollection{gii,
	title={{Gendering Human Development,National Statistical Office, Ministry of Statistics and Programme Implementation, Government of India}},
	year=2021,
}

@incollection{cbr,
	title={HEALTH AND FAMILY WELFARE STATISTICS IN INDIA 2019-20, Government of India},
	year={2020},
	howpublished={https://main.mohfw.gov.in/sites/default/files/HealthandFamilyWelfarestatisticsinIndia201920.pdf},
}

@article{sen1990development,
  title={Development as capability expansion},
  author={Sen, Amartya},
  journal={The community development reader},
  volume={41},
  pages={58},
  year={1990},
  publisher={Routledge New York}
}

@book{nussbaum2011creating,
	title={Creating capabilities},
	author={Nussbaum, Martha C},
	year={2011},
	publisher={Harvard University Press}
}

@article{sutcliffe2012computational,
	title={Computational modelling of trust and social relationships},
	author={Sutcliffe, Alistair and Wang, Di},
	journal={Journal of Artificial Societies and Social Simulation},
	volume={15},
	number={1},
	pages={3},
	year={2012}
}

@article{isles2000imprinted,
	title={Imprinted genes, cognition and behaviour},
	author={Isles, Anthony R and Wilkinson, Lawrence S},
	journal={Trends in cognitive sciences},
	volume={4},
	number={8},
	pages={309--318},
	year={2000},
	publisher={Elsevier}
}

@article{thompson2001genetic,
	title={Genetic influences on brain structure},
	author={Thompson, Paul M and Cannon, Tyrone D and Narr, Katherine L and Van Erp, Theo and Poutanen, Veli-Pekka and Huttunen, Matti and L{\"o}nnqvist, Jouko and Standertskj{\"o}ld-Nordenstam, Carl-Gustaf and Kaprio, Jaakko and Khaledy, Mohammad and others},
	journal={Nature neuroscience},
	volume={4},
	number={12},
	pages={1253--1258},
	year={2001},
	publisher={Nature Publishing Group}
}

@article{shaw2006longitudinal,
	title={Longitudinal mapping of cortical thickness and clinical outcome in children and adolescents with attention-deficit/hyperactivity disorder},
	author={Shaw, Philip and Lerch, Jason and Greenstein, Deanna and Sharp, Wendy and Clasen, Liv and Evans, Alan and Giedd, Jay and Castellanos, F Xavier and Rapoport, Judith},
	journal={Archives of general psychiatry},
	volume={63},
	number={5},
	pages={540--549},
	year={2006},
	publisher={American Medical Association}
}

@article{narr2007relationships,
	title={Relationships between IQ and regional cortical gray matter thickness in healthy adults},
	author={Narr, Katherine L and Woods, Roger P and Thompson, Paul M and Szeszko, Philip and Robinson, Delbert and Dimtcheva, Teodora and Gurbani, Mala and Toga, Arthur W and Bilder, Robert M},
	journal={Cerebral cortex},
	volume={17},
	number={9},
	pages={2163--2171},
	year={2007},
	publisher={Oxford University Press}
}

@article{albert2014serotonin,
	title={Serotonin-prefrontal cortical circuitry in anxiety and depression phenotypes: pivotal role of pre-and post-synaptic 5-HT1A receptor expression},
	author={Albert, Paul R and Vahid-Ansari, Faranak and Luckhart, Christine},
	journal={Frontiers in behavioral neuroscience},
	volume={8},
	pages={199},
	year={2014},
	publisher={Frontiers}
}

@article{ashraf2018macrogenoeconomics,
	title={The macrogenoeconomics of comparative development},
	author={Ashraf, Quamrul H and Galor, Oded},
	journal={Journal of Economic Literature},
	volume={56},
	number={3},
	pages={1119--55},
	year={2018}
}

@techreport{arbath2018diversity,
	title={Diversity and conflict},
	author={Arbath, Cemal Eren and Ashraf, Quamrul and Galor, Oded and Klemp, Marc PB and others},
	year={2018},
	institution={Working Paper}
}

@article{berg2016genetic,
	title={Genetic associations between personality traits and lifetime reproductive success in humans},
	author={Berg, Venla and Lummaa, Virpi and Rickard, Ian J and Silventoinen, Karri and Kaprio, Jaakko and Jokela, Markus},
	journal={Behavior genetics},
	volume={46},
	number={6},
	pages={742--753},
	year={2016},
	publisher={Springer}
}

@article{rimfeld2016true,
	title={True grit and genetics: Predicting academic achievement from personality.},
	author={Rimfeld, Kaili and Kovas, Yulia and Dale, Philip S and Plomin, Robert},
	journal={Journal of personality and social psychology},
	volume={111},
	number={5},
	pages={780},
	year={2016},
	publisher={American Psychological Association}
}

@misc{armstrong2019earliest,
	title={The Earliest Origins of Genetic Nurture: The Prenatal Environment Mediates the Association Between Maternal Genetics and Child Development},
	author={Armstrong-Carter, Emma and Trejo, Sam and Hill, Liam JB and Crossley, Kirsty L and Mason, Dan and Domingue, Benjamin W},
	journal={Psychological Science},
	pages={0956797620917209},
	year={2019},
	publisher={SAGE Publications Sage CA: Los Angeles, CA}
}

@misc{schmidt2018chips,
	title={Chips off the old block: how a father’s preconception exposures might affect the health of his children},
	author={Schmidt, Charles W},
	year={2018}
}

@article{kravari2015survey,
	title={A survey of agent platforms},
	author={Kravari, Kalliopi and Bassiliades, Nick},
	journal={Journal of Artificial Societies and Social Simulation},
	volume={18},
	number={1},
	pages={11},
	year={2015}
}



\end{document}